%% file: binarySMBH.tex
\documentclass[a4paper,fleqn, twocolumn]{cas-dc}
\usepackage[utf8]{inputenc}
\usepackage[numbers]{natbib}
\usepackage{hyperref}
\usepackage[switch]{lineno}
\usepackage{etoolbox}

\usepackage{amssymb}
\usepackage{amsmath}	
\usepackage{mathtools}
\usepackage{gensymb}
\usepackage{color}
\usepackage{enumitem}
\usepackage{textcomp}
\usepackage{multicol}
\usepackage{color}
\usepackage{epsfig}
\usepackage{color}
\usepackage{graphicx}
\usepackage{longtable}
\usepackage{hyperref}
\usepackage{soul, subfiles}
\usepackage{bibunits}
\usepackage{upgreek}

\usepackage[labelsep=endash]{caption}

\newcommand\arcsec{\mbox{$^{\prime\prime}$}}

\newcommand{\Oiii}{[O\,{\sc iii}]}

\begin{document}
\pagestyle{plain}
\shorttitle{Huang et al.}
\shortauthors{Y. Huang, D. Luo, Y.W. Zhang et al.}  
\title [mode = title]{A candidate milli-parsec-scale supermassive black hole binary revealed by optical periodic variability with a phase flip}
\author[1,2]{Yang Huang}
\ead{huangyang@ucas.ac.cn}
\fnmark[1]
\cormark[1]

\author[3,4]{Di Luo}
\fnmark[1]

\author[1]{Yangwei Zhang}
\fnmark[1]

\author[2]{Junqiang Ge}

\author[5]{Yuguang Chen}

\author[1,2]{Youjun Lu}
\ead{luyj@nao.cas.cn}
\cormark[1]

\author[6]{Shaoming Hu}
\ead{husm@sdu.edu.cn}
\cormark[1]

\author[1,2,7]{Jifeng Liu}
\ead{jfliu@nao.cas.cn}
\cormark[1]

\author[8,9]{Roberto Soria}

\author[10,11]{Hao Wu}

\author[10,11]{Qikang Feng}

\author[10,11]{Haozhu Fu}

\author[12]{Zikun Lin}

\author[1]{Shuyuan Wei}

\author[3,13]{Ning Jiang}

\author[14]{Jinming Bai}

\author[2]{Zhirui Li}

\author[15]{Nikolaus Z. Prusinski}

\author[15]{D.~Christopher Martin}

\author[15]{Mateusz Matuszewski}

\author[16]{Rosalie C. McGurk}

\author[15]{James D. Neill}

\affiliation[1]{organization={School of Astronomy and Space Science},
            addressline={University of Chinese Academy of Sciences}, 
            city={Beijing 101408},
            country={China}}
\affiliation[2]{organization={National Astronomical Observatories},
            addressline={Chinese Academy of Sciences}, 
            city={Beijing 100101},
            country={China}}
\affiliation[3]{organization={Department of Astronomy},
            addressline={University of Science and Technology of China}, 
            city={Hefei 230026},
            country={China}}
\affiliation[4]{organization={School of Physical Sciences},
            addressline={University of Science and Technology of China}, 
            city={Hefei 230026},
            country={China}}
\affiliation[5]{organization={Department of Physics},
            addressline={The Chinese University of Hong Kong}, 
            city={Hong Kong},
            country={China}}
\affiliation[6]{organization={Shandong Key Laboratory of Space Environment and Exploration Technology, School of Space Science and Technology, Institute of Space Sciences},
            addressline={Shandong University}, 
            city={Weihai 264209},
            country={China}}   
\affiliation[7]{organization={New Cornerstone Science Laboratory, National Astronomical Observatories},
            addressline={Chinese Academy of Sciences}, 
            city={Beijing 100101},
            country={China}}    
\affiliation[8]{organization={INAF-Osservatorio},
            addressline={Astrofisico di Torino}, 
            city={Pino Torinese I-10025},
            country={Italy}}
\affiliation[9]{organization={Sydney Institute for Astronomy, School of Physics},addressline={The University of Sydney}, 
            city={Sydney NSW 2006},
            country={Australia}}
\affiliation[10]{organization={Department of Astronomy, School of Physics},
            addressline={Peking University}, 
            city={Beijing 100871},
            country={China}}
\affiliation[11]{organization={Kavli Institute for Astronomy and Astrophysics},
            addressline={Peking University}, 
            city={Beijing 100871},
            country={China}}
\affiliation[12]{organization={Department of Astronomy},
            addressline={Xiamen University}, 
            city={Xiamen 361005},
            country={China}}
\affiliation[13]{organization={School of Astronomy and Space Sciences},
            addressline={University of Science and Technology of China}, 
            city={Hefei 230026},
            country={China}}      
\affiliation[14]{organization={Yunnan Observatories},
            addressline={Chinese Academy of Sciences}, 
            city={Kunming 650011},
            country={China}}  
\affiliation[15]{organization={Cahill Center for Astronomy and Astrophysics},
            addressline={California Institute of Technology}, 
            city={MC 249-17, Pasadena 91125},
            country={USA}}  
\affiliation[16]{organization={W.M. Keck Observatory},
            city={65-1120 Mamalahoa Hwy, Waimea 96743},
            country={USA}}  

\fntext[fn1]{These authors contributed equally to this work.}   

\cortext[1]{Corresponding authors}

\begin{keywords}
Time-domain survey \sep Supermassive black Holes \sep Observational astronomy \sep Gravitational wave\\

Submitted: 07-May-2026\\
Revised: 02-Sep-2026\\
Accepted: 07-Dec-2026
\end{keywords}

\maketitle

\begin{abstract}
Binary supermassive black holes (SMBHs) are expected from galaxy mergers, yet compelling sub-parsec candidates remain scarce. We report a candidate binary SMBH in the north-east nucleus of the dual AGN J0933+2114 ($z=0.172$). Decades of optical monitoring reveal a highly significant 299-day periodicity ($3\sigma$ above red noise), with a sudden, pronounced nearly half-cycle phase shift in 2022. Such behaviour is best explained by orbital Doppler-boosting modulation in an SMBH binary, with the two minidisks alternately dominating the emission.
The inferred separation of $\sim2$ milli-parsec (mpc) places it among the closest known candidates. We show that phase flips in periodic variability provide an efficient method to identify milli-parsec-scale SMBH binaries in time-domain surveys, particularly in the era of Vera C. Rubin Observatory, opening a new electromagnetic window onto low-frequency gravitational-wave sources.
\end{abstract}

\noindent
\section{Introduction}\label{sec:intro}
The closest spatially resolved supermassive black hole (SMBH) binary known to date is in the galaxy 0402+379, where Very Long Baseline Array (VLBA) observations reveal two active nuclei separated by $\sim7.3$~parsec (pc), still well above the ``final parsec'' scale \cite{2003AIPC..686..201M, 2005LRR.....8....8M}.
Among the indirect candidates identified through optical variability analyses, the most notable is OJ\,287, which has exhibited $\sim$12.2-year recurrent outbursts over the past century. 
These outbursts are widely interpreted as the result of a secondary SMBH periodically perturbing the accretion disk of a more massive primary \cite{1988ApJ...325..628S,2008Natur.452..851V}, with an estimated separation of $0.02$–$0.08$~pc \cite{2016ApJ...819L..37V}, placing the system firmly within the sub-parsec regime.
While similar candidates can be flagged through long-term variability monitoring \cite{2015Natur.518...74G, 2015MNRAS.453.1562G, 2016ApJ...827...56Z, 2016MNRAS.463.2145C, 2019ApJ...884...36L, 2020MNRAS.499.2245C, 2022arXiv220111633J, 2024MNRAS.52712154C, 2025ApJ...978...86L, 2025A&A...698A.192T, 2025arXiv250516884H} 
or through systematic velocity offsets in broad emission lines \cite{2013ApJ...775...49S, 2014ApJ...789..140L}, 
none have yet been definitively confirmed at mpc separations, where gravitational-wave (GW) radiation dominates.

\begin{figure*}
    \centering
    \includegraphics[width=\linewidth]{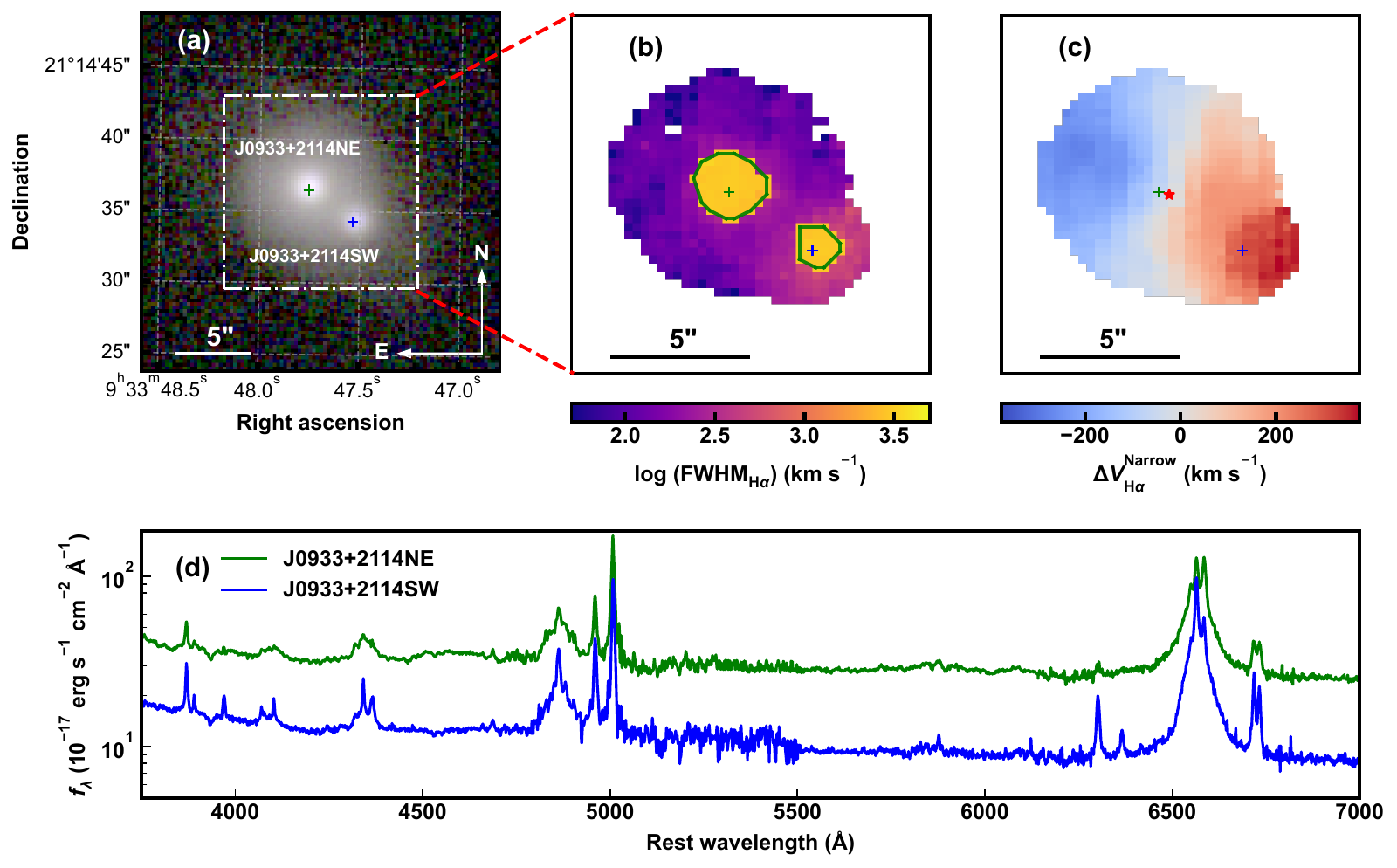}
    \caption{Morphology and spectroscopic analysis of J0933+2114.
(a) Composite RGB image of J0933+2114 constructed from Pan-STARRS1 $gri$ bands. 
The green and blue crosses mark the positions of the two optical cores, J0933+2114NE and J0933+2114SW, respectively. 
(b) Two-dimensional map of the full width at half maximum (FWHM) of the H$\alpha$ line derived from Keck Cosmic Web Imager (KCWI) observations. 
For each pixel, the FWHM of the broad component is shown when detected; otherwise, that of the narrow component is used (see the \textit{Spectral analysis} Section in Supplementary Materials). 
The broad-line regions (outlined by the thick green contour indicating FWHM $> 2000$~km\,s$^{-1}$) are clearly concentrated around both nuclei. 
(c) Two-dimensional line-of-sight velocity map of J0933+2114, obtained from the narrow-component H$\alpha$ emission, after removing the systemic redshift of the entire system.
The red star marks the kinematic center obtained from a rotating-disk model fit (see Supplementary Materials). 
(d) KCWI spectra of J0933+2114NE (green) and J0933+2114SW (blue), obtained by stacking the fluxes within the two green ellipses shown in panel (b).}
    \label{fig:spec_rep}
\end{figure*}

\section{Phase-flip periodic variability}
In this study, we report the discovery of a possible triple SMBH system in J093347.76+211436.4 (hereafter J0933+2114).  
The system was initially identified as a dual active galactic nucleus (AGN) at a redshift of $z=0.172$ through long-slit spectroscopy obtained with the Yunnan Faint Object Spectrograph and Camera (YFOSC) on the Lijiang 2.4-meter Telescope (LJT; \cite{2021AJ....162..289Z}).  
Pan-STARRS imaging \cite{Pan-STARRS1} (Fig.~\ref{fig:spec_rep}a) resolves two optical nuclei separated by $4.1^{\prime\prime}$, corresponding to a projected distance of 12\,kiloparsec (kpc) at the system’s redshift.
Follow-up integral-field spectroscopy with the Keck Cosmic Web Imager (KCWI; Fig.~\ref{fig:spec_rep}b) confirms that both nuclei host Type\,1 AGNs, as indicated by broad Balmer emission lines with full widths at half maximum (FWHMs) exceeding 2000\,km\,s$^{-1}$ (see Table~\ref{tab:J0933BHmass} online).  
The north-east nucleus (J0933+2114NE) coincides with the galaxy’s photometric and kinematic centers (Fig.~\ref{fig:spec_rep}c), whereas the south-west nucleus (J0933+2114SW) is an offset AGN.  
Single-epoch virial estimates from the nuclear broad-line spectra (Fig.~\ref{fig:spec_rep}d) yield black hole masses of $\log(M_{\mathrm{BH}}/M_{\odot}) = 8.19 \pm 0.49$ for J0933+2114NE and $\log(M_{\mathrm{BH}}/M_{\odot}) = 8.07 \pm 0.52$ for J0933+2114SW (see Table~\ref{tab:J0933BHmass} online).

\begin{figure*}[!t]
\centering 
\includegraphics[width=0.8\linewidth]{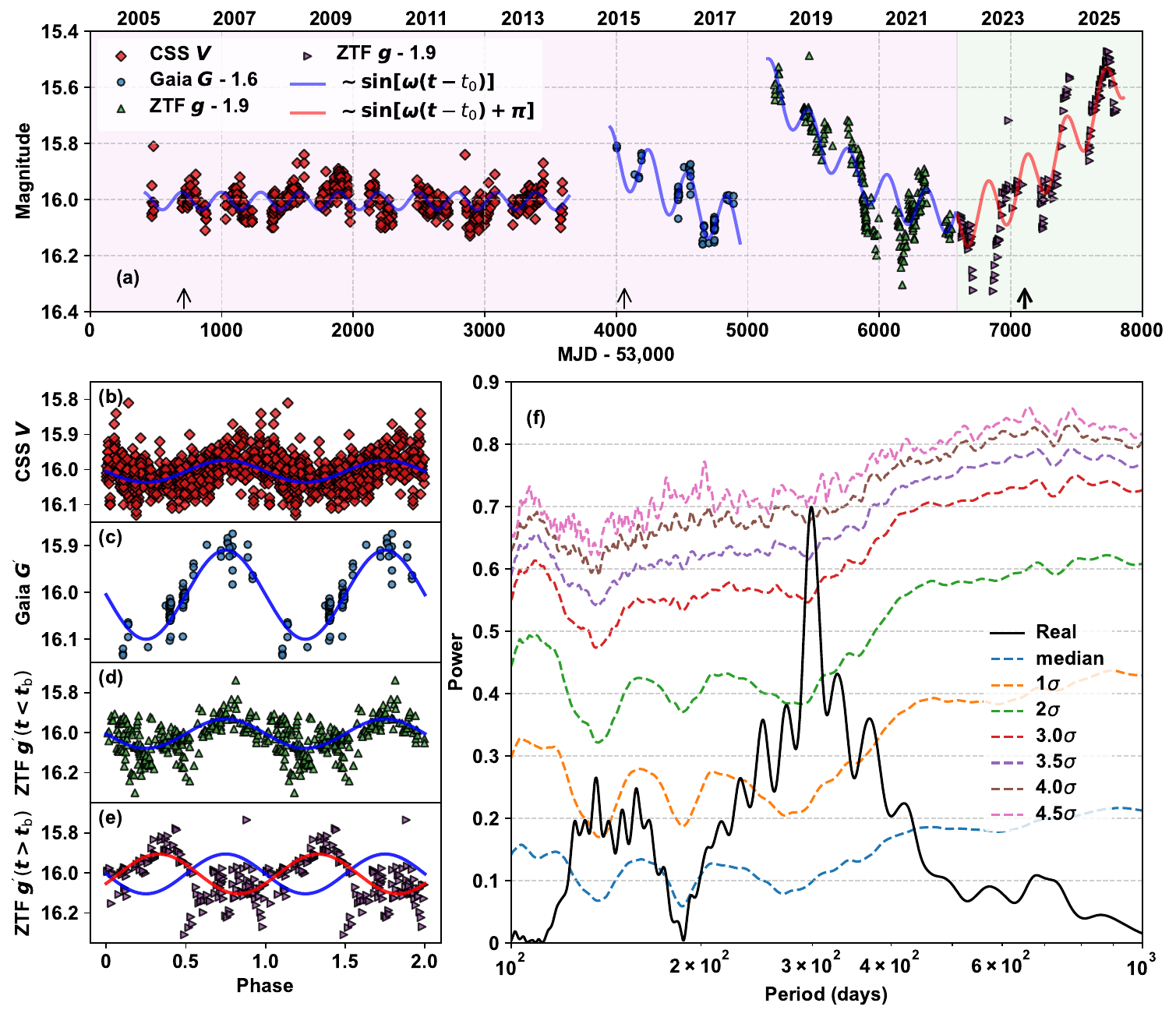} 
\caption{Light-curve decomposition and period analysis of J0933+2114NE. 
(a) Composite light curve dominated by the NE nucleus. Purple and green shading mark the pre- and post–phase-shift intervals. 
Data from the Catalina Real-time Transient Survey / Catalina Sky Survey (CRTS/CSS) ($V$ band), \textit{Gaia} ($G$ band), and the Zwicky Transient Facility (ZTF) ($g$ band) are shown as red diamonds, blue circles, and green triangles; right-pointing and right-leaning triangles distinguish pre- and post-shift measurements. Blue and red curves show the best-fitting long-term trend plus sinusoidal model. 
Here, the sinusoidal model is intended to describe the coherent periodic component rather than every individual fluctuation in the light curve, which also contains stochastic AGN variability; around the phase-shift epoch, the modulation is further expected to weaken because the Doppler-boosted contributions from the two accreting black holes become comparable and partially cancel (see the \textit{Physical origin of periodic flux modulation, phase shift, and long-term trends} Section in Supplementary Materials for more details).
The reference epoch $t_{0}$ corresponds to MJD~$\sim$59140 (see Fig.~\ref{fig:decay} online); the phase shift occurred on 11 January 2022 (MJD~$\sim$59590). For visualization only, the \textit{Gaia} and ZTF light curves have been shifted vertically by empirical offsets, as indicated in the figure, to approximately align their mean levels with the CSS light curve. A physical cross-band calibration is difficult because the three surveys include different fractions of light from the SW nucleus and the host galaxy owing to their different point spread functions (PSFs), pixel scales, and effective apertures; we therefore apply only empirical shifts here. The three black up arrows refer to the dates of the three spectra used in this work.
(b)–(e) Phase-folded light curves for each segment. In (e), the blue line shows the phase predicted from the pre-shift solution, demonstrating a clear deviation from expectation. The variability amplitudes are 0.03\,mag in CSS, 0.10\,mag in \textit{Gaia}, and 0.07–0.10\,mag in ZTF. The small CSS amplitude reflects its coarse 2.5-arcsec resolution, which allows host-galaxy and companion-nucleus light to enter the aperture and dilute the intrinsic variability; similar but much weaker contamination is expected in ZTF and \textit{Gaia}.
(f) Final periodogram (solid) from the combined datasets, together with red-noise profiles from damped random-walk simulations (dashed; see the \textit{DRW analysis} Section in Supplementary Materials), confirming a period of $P_{0}=299.05$\,days.} \label{fig:lc} 
\end{figure*}

Large-scale optical time-domain surveys have monitored J0933+2114 nearly continuously over the past two decades, including the Catalina Real-time Transient Survey / Catalina Sky Survey \cite{2009ApJ...696..870D} (CRTS/CSS; April 2005–October 2013), \textit{Gaia} Data Release 3 \cite{2023A&A...674A...1G} (July 2014–May 2017), and the Zwicky Transient Facility \cite{2019PASP..131a8002B} (ZTF; March 2018–May 2025).  
The light curve of J0933+2114NE exhibits significant variability across all three datasets (see Fig.~\ref{fig:lc}a).
A Lomb-Scargle periodogram of the combined CRTS/CSS $V$-band, \textit{Gaia} $G$-band, and ZTF $g$-band light curves identifies a strong periodic signal (see the \textit{Lomb-Scargle periodogram} Section in the Supplementary Materials).  
A sudden phase shift of approximately half a cycle around 11 January 2022 (MJD\,$\sim$\,59590) slightly distorts the power spectrum, but after correcting for this shift, the light curves converge on a coherent periodicity of $299$\,days.  
The phase-folded light curves from all surveys are well described by a sinusoidal model with this period (see Fig.~\ref{fig:lc}b-e).  
Damped random-walk (DRW) simulations (see the \textit{DRW analysis} Section in Supplementary Materials) show that reproducing the observed modulation through stochastic AGN variability (‘red-noise’) is disfavored at $4\sigma$ (see Fig.~\ref{fig:lc}f) locally, and remains disfavored at $\sim 3\sigma$ after accounting for the look-elsewhere effect across the searched period range (see the \textit{DRW analysis} Section in Supplementary Materials), pointing toward a genuinely periodic driver.

\section{A candidate mpc SMBH binary in a dual AGN system}
The striking, long-term quasi-periodic optical variability, spanning a temporal baseline of more than 24 cycles, can be naturally explained by the orbital motion of an SMBH binary.
The nearly sinusoidal shape of the light curve suggests that the modulation arises predominantly from relativistic Doppler boosting \cite{2015Natur.525..351D}: as the binary orbits, the line-of-sight velocity of the dominant minidisk varies periodically, producing smooth flux variations.
If the two components have comparable masses and maintain their own accretion flows, their relative contributions to the total radiation may alternate due to episodic accretion modulations or variations in radiative efficiency. 
 A similar mechanism has been demonstrated in numerical simulations of binary protostars accreting from a circumbinary disk, where apsidal precession of an eccentric disk alters the gas-stream geometry and switches preferential accretion between the two components \cite{2016ApJ...827...43M,2023ARA&A..61..517L}. Such disk-driven switching provides a natural pathway for the dominant minidisk to alternate.
In this scenario, the observed half-cycle phase flip occurs as the Doppler-boosted emission from the initially dominant minidisk fades, while the initially subdominant minidisk brightens and gradually takes over as the primary source of modulation.
As radiation dominance alternates, the long-term light curve is expected to show a V-shaped transition from a gradual decline to a steady rise in flux, precisely as observed (see  Fig.~\ref{fig:lc}a).
To test this interpretation, we implemented a simple model that reproduces the full observed light curve, in which the two minidisks alternately dominate as their accretion rates vary (see the \textit{Physical origin of periodic flux modulation, phase shift, and long-term trends} Section in the Supplementary Materials and Fig.~\ref{fig:BH_LC_interp}).  This model further constrains the allowed mass ratio of the SMBH binary and the inclination of the binary orbital plane (see Fig.~\ref{fig:exp_boost}).
Future observations over a longer temporal baseline will critically test and better constrain this scenario.

\begin{figure*}
    \centering
    \includegraphics[width=\linewidth]{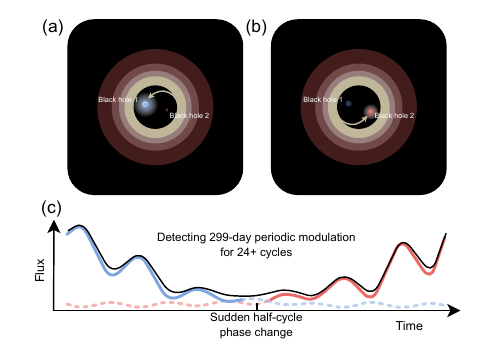}
    \caption{Schematic illustration of the alternating dominance of two black-hole minidisks and the resulting V-shaped light curve.
(a) The minidisk around the first black hole dominates the emission but gradually fades, producing the declining blue light curve in panel (c).  
(b) The minidisk around the second black hole becomes dominant, while the variability period remains unchanged and the phase shifts by half a cycle, giving rise to the rising red light curve and completing the V-shaped profile.  
(c) The observed black light curve results from the combined relativistic Doppler boosting of the two minidisks as their dominance alternates.
We note that the transition near the bottom of the V-shaped profile is not instantaneous: the phase reversal occurs over a finite interval, during which the two minidisks contribute comparably, and the periodic modulation may temporarily disappear.}
    \label{fig:BH_LC_interp}
\end{figure*}

\begin{figure*}
    \centering
    \includegraphics[width=\linewidth]{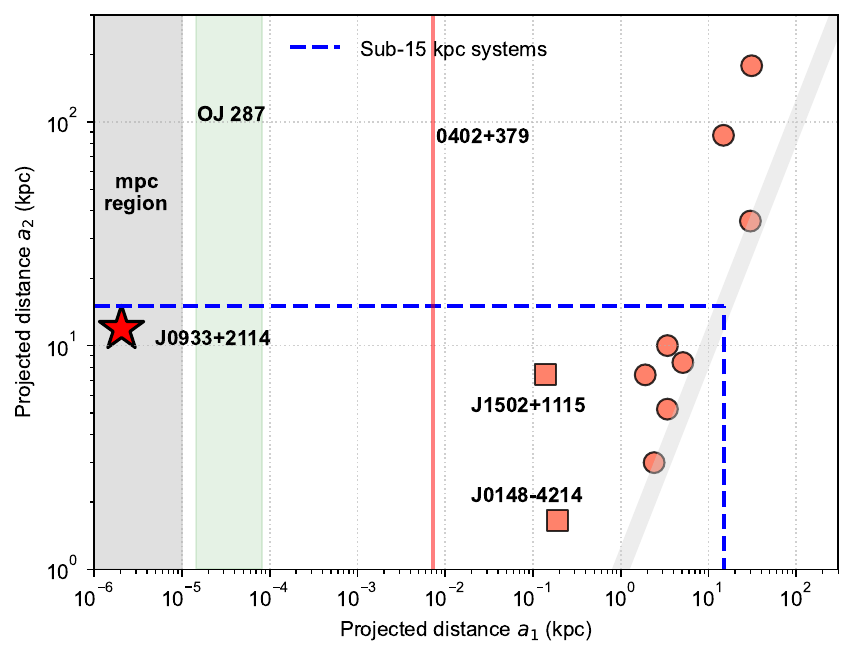}
    \caption{Projected separations of candidate triple SMBH systems.
The axes show the smallest ($a_1$) and second smallest ($a_2$) separations among SMBHs in known candidate triple systems.
Blue dashed lines highlight systems with separations below 15\,kiloparsec (kpc). 
The grey diagonal line indicates a ratio of unity.
The red line indicates the closest spatially resolved dual AGN system in the galaxy 0402+379.
The green shaded region corresponds to the closest candidate SMBH binary OJ~287 inferred from long-term light-curve monitoring, with separations of 0.02–0.8~parsec (pc).
Two squares indicate the only two known triple SMBH systems containing a close pair with a separation smaller than one kpc.
The gray-shaded region marks the milli-parsec (mpc) scale, encompassing J0933+2114.}
    \label{fig:sep}
\end{figure*}

We also considered four alternative scenarios (see details in the \textit{Physical origin of periodic flux modulation, phase shift, and long-term trends} Section in the Supplementary Materials). 
(1) A transient hotspot in the inner accretion disk of a single SMBH could, in principle, generate quasi-periodic variability. However, such a hotspot cannot sustain the long-term, V-shaped trend observed in the light curve, nor can it naturally produce the sudden half-cycle phase flip, making this scenario untenable.
(2) A precessing jet associated with either a single or a binary SMBH could produce optical modulation via non-thermal emission. However, the radio-quiet nature of J0933+2114NE, with a radio loudness well below $R=10$, implies that any relativistic jet is very weak. As a result, non-thermal jet emission is unlikely to play a dominant role in the optical band, making jet precession an implausible explanation for the observed optical periodicity.
(3) A precession-induced shifted flare, as invoked for OJ~287, could alter the timing of a single flare cycle and create an apparent offset. However, such a mechanism cannot account for the smooth, symmetric, and strongly sinusoidal variability of J0933+2114NE, which is fundamentally inconsistent with flare-driven behaviour.
(4) In a binary SMBH, unstable accretion-driven infall at the cavity edge can induce modulations on the orbital timescale. However, such a mechanism typically produces bursty or sawtooth-like variability, rather than the smooth sinusoidal modulation observed here. Moreover, accretion-driven cycles do not naturally induce a sudden half-cycle phase flip, making this explanation difficult to reconcile with the observations.

If J0933+2114NE is interpreted as an SMBH binary with a total mass of $\log(M_{\mathrm{BH}}/M_{\odot}) = 8.19 \pm 0.49$, the observed 299-day period corresponds to an orbital separation of only about 2 mpc, assuming a circular orbit. 
Such an extraordinarily compact configuration places the system firmly in the regime 
where GW radiation dominates the orbital evolution \cite{1964PhRv..136.1224P}. 
For a moderate mass ratio of $q \approx 0.5$, the GW inspiral time is only about fifteen thousand years (observer-frame, see the \textit{Period decay} Section in the Supplementary Materials), indicating that the system is being observed in an exceptionally short-lived evolutionary phase.
J0933+2114NE thus represents a rare case of an SMBH binary in the rapid, GW-driven decay phase, whereas most binaries that reach the last-parsec regime are expected to remain at separations $\gtrsim 0.01$~pc~\cite{2008ApJS..174..455B, 2025CQGra..42k3001L}.

Beyond photometric variability, an SMBH binary is often expected to induce periodic motion of its accretion-powered broad-line region (BLR) \cite{2010ApJ...725..249S}. J0933+2114NE has been spectroscopically monitored for nearly two decades, from the first SDSS spectrum in 2005 to the most recent KCWI observations in 2023, revealing remarkably stable broad Balmer lines with symmetric, nearly Gaussian profiles and no significant variations in FWHM or shape (see the \textit{Modeling the geometric structure of BLR of J0933+2114NE} Section in the Supplementary Materials). This apparent stability might seem to contradict BLR-based searches for SMBH binaries, but it is fully consistent with expectations for a tight system. The BLR method is largely effective for binaries with wide orbital separations of roughly 0.1-1~pc, comparable to the BLR size. By contrast, J0933+2114NE has a binary separation of merely 2~milli-parsecs, far smaller than the BLR size of $0.09$~pc inferred from detailed Markov Chain Monte Carlo (MCMC) modeling. 
The BLR lies well outside the binary’s dynamical sphere of influence and exhibits a non-edge-on, nearly spherical geometry (see the \textit{Modeling the geometric structure of BLR of J0933+2114NE} Section in the Supplementary Materials), providing a natural explanation for the decade-long stability of the broad-line profiles.

The binary interpretation of J0933+2114NE, together with the type 1 AGN nature of J0933+2114SW, identifies J0933+2114 as a candidate triple SMBH system, hosting the most compact innermost binary among known candidates \cite{2014Natur.511...57D, 1984ApJ...279...13T, 2007ApJ...662L...1D, 2008ApJ...683L.119B, 2011ApJ...743L..37S, 2011ApJ...736L...7L, 2012ApJ...746L..22K, 2013MNRAS.431.1019F, 2019ApJ...887...90L, 2026A&A...712A..80U} (Fig.~\ref{fig:sep}).
Stellar velocity dispersion measurements from KCWI spectra indicate that J0933+2114SW has negligible contribution from a stellar bulge, while its broad-line velocity is offset by $140 \pm 44$ km s$^{-1}$ relative to the local velocity predicted by the galaxy rotation curve, implying high-velocity motion (see \textit{The possible origin of J0933+2114SW} Section in the Supplementary Materials). 
These properties suggest that the third SMBH may have been ejected in a three-body interaction with the central binary. 
By modeling the host galaxy potential from the rotation curve and integrating its orbit backward, we estimate that the ejection occurred $150 \pm 30$ Myr ago following a close encounter with the binary (see the \textit{The possible origin of J0933+2114SW} Section in the Supplementary Materials).  
This scenario naturally accounts for the current configuration: a tightly bound central SMBH binary accompanied by a third, high-velocity SMBH lacking a surrounding stellar bulge (see Fig.~\ref{fig:cartoon}). 
If confirmed, J0933+2114 offers a compelling example of how three-body interactions can help overcome the long-standing ``final parsec problem''.
Alternative formation pathways, such as galaxy mergers alone producing this configuration, cannot be excluded and warrant further detailed modeling. 

\section{Phase-flip variability: probing compact SMBH binaries and their GW implications}
\begin{figure*}
    \centering
    \includegraphics[width=\linewidth]{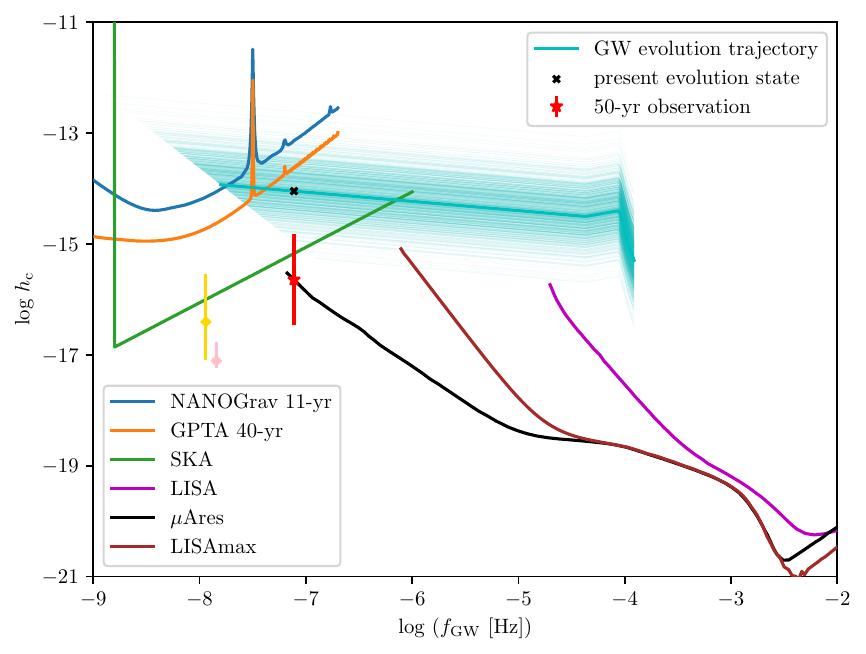}
    \caption{Predicted gravitational-wave evolution of J0933+2114NE. 
    The dark cyan curve shows the gravitational-wave inspiral–merger–ringdown evolution modeled with the PhenomA waveform \cite{Ajith2007}, assuming a mass ratio of $q=0.5$, with the black cross indicating the current state of the system. 
    To illustrate parameter uncertainties, we generate 1000 realizations by sampling the total black hole mass from a lognormal distribution ($\mu=10^{8.19}\,M_\odot$, $\sigma=0.49$ dex) and adopting a uniform mass ratio distribution of $q \in [0.4, 0.6]$. The resulting evolutionary tracks, spanning from an assumed lifetime of $10^6$ yr to coalescence, are shown as faint cyan curves. The black cross marks the current evolutionary state.
    The red star with error bar denotes the uncertainty in the characteristic strain $h_c$ for a 50-year PTA observation, derived from 10,000 realizations and corresponding to the 0.1587 and 0.8413 quantiles.
     For comparison, the yellow and pink diamonds with error bars denote 50-year observations for two well-known binary candidates, PG 1302-102 \cite{2015Natur.518...74G}, and J0252 \cite{2021MNRAS.500.4025L}, respectively.
    Sensitivity curves for reference include the NANOGrav 11-yr dataset \cite{NANOGrav2019}, the GPTA 40-yr data \cite{Baier2025}, the SKA (e.g., \cite{Moore2015}), LISA \cite{Robson2019}, LISAmax \cite{2023CQGra..40s5022M} and $\mu$ARES \cite{2021ExA....51.1333S}.}
    \label{fig:GW}
\end{figure*}

Continued monitoring of J0933+2114NEmay reveal additional half-cycle phase flips, providing a critical test of the SMBH binary scenario and of the proposed alternation in minidisk dominance.
At the same time, this system represents a promising GW source candidate: its orbital period corresponds to a GW frequency of roughly $10^{-7}$~Hz, lying between the sensitivity ranges of pulsar timing arrays and space-based interferometers, but marginally accessible to future mission $\mu$ARES \cite{2021ExA....51.1333S}. 
 Notably, such a GW signal appears to be among the strongest expected from known SMBH binary candidates (see Fig.~\ref{fig:GW}).
As a candidate SMBH binary entering the GW-dominated regime, J0933+2114NE offers a unique laboratory for probing the final stages of SMBH coalescence and opens new avenues for systematic searches for compact binaries using periodicity and phase-flip signatures as observational anchors, especially in the era of large time-domain surveys, e.g., the Legacy Survey of Space and Time (LSST)~\cite{2019ApJ...873..111I}.

\paragraph*{\rm{\textbf{Conflict of interest:}}}
The authors declare that they have no conflict of interest.

\paragraph*{\rm{\textbf{Acknowledgments:}}}
Y.H. acknowledges the support from the National Science Foundation of China (12422303), the Fundamental Research Funds for the Central Universities (118900M122, E5EQ3301X2, and E4EQ3301X2), the Strategic Priority Research Program of the Chinese Academy of Sciences (XDB0550103), and the National Key R\&D Programme of China (2023YFA1608303).
Y.C. is supported by the Direct Grant for Research (grant No. C0010-4053720) from the Faculty of Science, the Chinese University of Hong Kong. Y.L. is partly supported by the National Key Research and Development Program of China (2020YFC2201400 and 2022YFC2205201) and the National Astronomical Observatory of China (E4TG660101).
S.M.H. acknowledges support from the NSFC grant (12373015).
J.F.L. acknowledges support from NSFC grant (12588202), from the Strategic Priority Research Program of the Chinese Academy of Sciences (XDB0550000), from the National Key R\&D Programme of China (2023YFA1608300), and support from the New Cornerstone Science Foundation through the New Cornerstone Investigator Program and the XPLORER PRIZE.
J.G. acknowledges support from the National Astronomical Observatories of the Chinese Academy of Sciences (E4ZR0510), the Beijing Municipal Natural Science Foundation (grant No. 1242032), the National Key R\&D Programme of China (2023YFA1607904), and the Youth Innovation Promotion Association of the Chinese Academy of Sciences (grant No. 2022056).

This work is based on data obtained at the W. M. Keck Observatory, which is operated as a scientific partnership among the California Institute of Technology, the University of California, and the National Aeronautics and Space Administration. The Observatory was made possible by the generous financial support of the W. M. Keck Foundation. The authors wish to recognize and acknowledge the very significant cultural role and reverence that the summit of Maunakea has always had within the indigenous Hawaiian community.  We are most fortunate to have the opportunity to conduct observations from this mountain. The authors thank the W. M. Keck Observatory staff and the commissioning team for the KCWI for making this study possible.

\paragraph*{\rm{\textbf{Author contributions:}}}
Yang Huang led the project, discovered the source, drafted the manuscript, and participated in discussions at all stages of the work.
Di Luo performed the light-curve analysis, developed the theoretical models, carried out the gravitational-wave-related calculations, and contributed to the writing of several sections.
Yangwei Zhang conducted the spectroscopic analysis and contributed to the writing of relevant sections.
Junqiang Ge carried out the broad-line region modeling and contributed to the writing of relevant sections.
Yuguang Chen was responsible for the reduction and analysis of the KCWI data and contributed to the writing of relevant sections.
Youjun Lu contributed to the theoretical interpretation of the light curves and revised the manuscript.
Shaoming Hu participated in multiple core aspects of the project, with a particular focus on the light-curve analysis.
Jifeng Liu co-led the project with Yang Huang, played a central role in the theoretical interpretation, and led the overall revision of the manuscript.
Roberto Soria contributed to discussions at multiple stages and provided suggestions that improved the interpretation of the results.
Hao Wu participated in the measurement of the galaxy rotation curve and kinematic modeling, and contributed to the writing of relevant sections.
Qikang Feng constructed the galactic gravitational potential model by fitting the rotation curve and contributed to the writing of relevant sections.
Haozhu Fu carried out the backward orbital integration analysis and contributed to the writing of relevant sections.
Zikun Lin performed the X-ray data analysis.
Shuyuan Wei carried out the radio data analysis.
Ning Jiang contributed to the analysis and interpretation of the light curves.
Jinming Bai contributed to the Lijiang spectroscopic observations and related analysis.
Zhirui Li contributed to discussions and assisted with the preparation of figures.
Nikolaus Z. Prusinski, D. Christopher Martin, Mateusz Matuszewski, Rosalie C. McGurk, and James D. Neill participated in the KCWI observations.

\paragraph*{\rm{\textbf{Appendix A. Supplementary material:}}}
Supplementary material to this article can be found online.


\bibliographystyle{scibull}
\bibliography{lirichref}

\clearpage

\begin{bibunit}[scibull]
\input{supp.tex}
\putbib[lirichref]
\end{bibunit}

\end{document}

%% file: supp.tex
\onecolumn
\makeatletter
\renewcommand{\clearpage}{%
  \if@twocolumn
    \onecolumn
    \vspace*{\fill}
    \vspace*{\fill}
    \newpage
    \twocolumn
  \else
    \newpage
  \fi}
\makeatother
\setcounter{section}{0}
\renewcommand{\thesection}{S\arabic{section}}
\setcounter{equation}{0}
\renewcommand{\theequation}{S\arabic{equation}}
\setcounter{figure}{0}
\renewcommand{\thefigure}{S\arabic{figure}}
\setcounter{table}{0}
\renewcommand{\thetable}{S\arabic{table}}


\section*{\centering\LARGE Supplementary Materials for \\ A candidate milli-parsec-scale supermassive black hole binary revealed by optical periodic variability with a phase flip}

\vspace{3em} 

\subsection*{\rm{\textbf{Materials and Methods}}}

\subsubsection*{\rm{\textbf{Observations and data analysis}}}
We used data from multiple facilities across different wavelengths, including ROSAT (X-ray), XMM-Newton (X-ray), and eROSITA (X-ray); the Catalina Real-time Transient Survey (CRTS; optical), \textit{Gaia} (optical), the Zwicky Transient Facility (ZTF; optical), Pan-STARRS1 (optical), the Sloan Digital Sky Survey (SDSS; optical), the Lijiang 2.4\,m telescope (optical), and the Keck Cosmic Web Imager (KCWI; optical); the VLA FIRST survey (radio), the VLASS survey (radio) and the Rapid ASKAP Continuum Survey (RACS; radio).
In the following sections, we describe these datasets and their reduction procedures in detail.
Throughout this work, we adopt a standard $\Lambda$CDM cosmology with $H_0 = 70$\,km\,s$^{-1}$\,Mpc$^{-1}$, $\Omega_m = 0.3$, and $\Omega_\Lambda = 1 - \Omega_m = 0.7$, where Mpc refers to megaparsec. Using the cosmology calculator of \cite{2006PASP..118.1711W}, the redshift of $z = 0.172$ for J0933+2114 corresponds to a luminosity distance of 829.5\,Mpc.

\paragraph*{\rm{\textbf{Time-series data.}}}

\subparagraph{\rm{\textbf{CRTS Data.}}}
The Catalina Real-time Transient Survey (CRTS) \cite{2009ApJ...696..870D, 2011arXiv1102.5004D} began operations in 2004 and uses three wide-field telescopes to search for optical transients across the sky between declinations $-75^{\circ} < \delta < +65^{\circ}$. Regions with Galactic latitude $|b| < 15^{\circ}$ are generally excluded to avoid severe source crowding. The three facilities contributing to CRTS are the 0.7\,m Catalina Schmidt Survey (CSS) and the 1.5\,m Mount Lemmon Survey (MLS), both located near Tucson, Arizona, and the 0.5\,m Siding Spring Survey (SSS) at Siding Spring Observatory, Australia.

In this study, we use the data obtained with the 0.7\,m CSS telescope between 2005 April and 2013 October, as released in CSDR2\footnote{\url{http://nesssi.cacr.caltech.edu/DataRelease/}}. The typical CSS magnitude range is $11 < V_{\rm CSS} < 19$. Although J0933+2114 is also monitored by MLS, only 48 observations are available, so we exclude them to avoid potential systematics between the CSS and MLS datasets. J0933+2114 is not covered by SSS. We further restrict the CSS photometry by retaining only those data points with reported uncertainties smaller than 0.08\,mag.
The CSS pixel scale of $2.5\arcsec$, combined with a typical seeing of $2-3\arcsec$, renders the two optical cores unresolved. As a result, each downloaded photometric data point includes contributions from J0933+2114NE, J0933+2114SW, and the surrounding host galaxy.

\subparagraph*{\rm{\textbf{Gaia.}}}
We queried the \textit{Gaia} DR3 \cite{2023A&A...674A...1G} light curves for J0933+2114NE using epoch photometry from the {\tt Vizier} database\footnote{\url{https://vizier.cds.unistra.fr/}}. Owing to \textit{Gaia}'s extremely high spatial resolution, with a typical PSF of $\sim100$\,mas, the photometry predominantly reflects the contribution from the J0933+2114NE nucleus, although some contamination from the host galaxy remains.

\subparagraph*{\rm{\textbf{ZTF.}}}
We obtained the Zwicky Transient Facility (ZTF) light curves of J0933+2114NE through the ZTF \cite{2019PASP..131a8002B, 2019PASP..131a8003M} forced photometry service\footnote{\url{https://ztfweb.ipac.caltech.edu/cgi-bin/requestForcedPhotometry.cgi}}. The photometric data were filtered, and the scientific light curves were constructed following the criteria described in \cite{2023arXiv230516279M}. For each data point, we required the total signal-to-noise ratio to be greater than 10. The differential technique allows direct monitoring of the nuclear flux variations; however, the modest pixel scale ($1.01\arcsec$ per pixel) combined with a typical seeing of $\sim 2\arcsec$ introduces considerable uncertainties in the analysis.
For the ZTF light curves, we adopted the total-flux method recommended by the ZTF Forced Photometry Service for variable sources, rather than using the pure differential-flux light curves. In this method, the reference-image source flux is added to the differential forced-photometry flux, so that the pre-existing flux of the variable source is retained.

The survey-dependent differences described above, in particular the different pixel scales, point spread functions (PSFs), seeing conditions, effective apertures or windows, and flux-extraction methods, make it difficult to place the CSS, \textit{Gaia}, and ZTF light curves on a single physically calibrated photometric scale. Although approximate color terms among CSS $V$, \textit{Gaia} $G$, and ZTF $g$ can in principle be estimated from the observed spectra, such a correction alone is insufficient for this source. J0933+2114 is an extended double-nucleus system, and the three surveys include different fractions of light from J0933+2114NE, J0933+2114SW, and the host galaxy. This effect is most severe for CSS, where the two nuclei are unresolved, and the intrinsic variability of J0933+2114NE is strongly diluted by the SW nucleus and the host galaxy. Therefore, stitching the three datasets into a single smooth light curve would require detailed modeling of the bandpass-dependent host contribution, the SW-nucleus contamination, and the survey-dependent aperture/PSF effects. In Fig.~\ref{fig:lc}, we therefore apply only empirical vertical shifts to the \textit{Gaia} and ZTF light curves for visualization, rather than performing a physical cross-band calibration.

\paragraph*{\rm{\textbf{Spectroscopic data.}}}

\subparagraph{\rm{\textbf{SDSS.}}}
The spectrum of our target, J0933+2114NE, was retrieved from the Sloan Digital Sky Survey Data Release~7 (SDSS DR7; \cite{Schneider2010}). The observation was carried out on 9~December~2005 (plate--MJD--fiberID: 2292--53713--272) using the SDSS spectrographs with a $3\arcsec$ fiber aperture, covering the optical wavelength range of approximately 3800--9200\,\AA. The spectrum has a signal-to-noise ratio of $\sim$18.7 and a spectral resolving power of $R \approx 2000$, corresponding to an instrumental velocity dispersion of $\sigma \sim 60$--$70\,\mathrm{km\,s^{-1}}$ \cite{Smee2013}.

\subparagraph*{\rm{\textbf{Lijiang 2.4 meter}}} 
Long-slit spectra of J0933+2114 were obtained on 10 February 2015 with the Yunnan Faint Object Spectrograph and Camera (YFOSC) mounted on the 2.4\,m Lijiang Telescope (LJT) at Yunnan Observatories, as part of the ASTRO-DARING campaign \cite{zhang2021a}. The observations employed the G8 grism and a slit width of $1.8\arcsec$, comparable to the typical seeing conditions during the night. This setup provides wavelength coverage from 5100 to 9600\,\AA\ with a spectral resolving power of $R \sim 400$.
To probe potential spectral variability, we obtained a new spectrum of J0933+2114 on 2 June 2023 with the same observational configuration as before.
The raw 2D spectra of J0933+2114 were reduced following standard procedures,  including bias subtraction, flat-fielding, wavelength and flux calibration, and extraction of one-dimensional spectra. Details of the reduction pipeline can be found in Ref. \cite{zhang2021a}.

\subparagraph*{\rm{\textbf{KCWI}}} 

Observations with the Keck Cosmic Web Imager (KCWI) were carried out on 5 and 20 June 2023 during the commissioning of the red channel \cite{morrissey18}, which extends the spectral coverage of the instrument to $\gtrsim 5600$~\AA\ and complements the existing blue channel. On both nights, we employed the medium image slicer, providing a field of view of $\simeq 16\arcsec \times 20\arcsec$. The slicer consists of 24 slices, each with a width of $\simeq 0.7\arcsec$. KCWI operates in a seeing-limited mode, with typical seeing of $0.8\arcsec$.
On 5 June 2023, the observations were obtained under clear conditions near $18^\circ$ twilight. The blue channel used the BL grating centered at 4500~\AA, delivering spectral coverage of $\simeq 3580$--5580~\AA\ at a resolving power of $R \sim 2000$. The red channel employed the RL grating centered at 8000~\AA, covering $\simeq 6465$--9775~\AA, also at $R \sim 2000$. The blue-channel data consist of four exposures with a total integration time of $120 + 240 + 600 \times 2 = 1560~\mathrm{s}$, while the red-channel data comprise six exposures totaling $120 + 240 + 300 \times 4 = 1560~\mathrm{s}$. This configuration results in a spectral gap that excludes the H$\beta$ and \Oiii\ emission lines.
To fill this gap, additional observations were obtained on 20 June 2023 using the RL grating centered at 7000~\AA, yielding spectral coverage of $\simeq 5600$--8785~\AA\ at $R \sim 2000$ and a total exposure time of $100 + 200 + 380 = 680~\mathrm{s}$. These data were taken during significant twilight and therefore exhibit elevated noise levels. Consequently, only the $\simeq 5600$--6465~\AA\ wavelength range from the second night is used in this work.

Data reduction was performed using the KCWI data reduction pipeline (\texttt{KCWI DRP})\footnote{\url{https://github.com/Keck-DataReductionPipelines/KCWI_DRP}}, with improvements from \texttt{KCWIKit} \cite{prusinski24}, following the methodology outlined in Ref.~\cite{chen23}. The \texttt{KCWI DRP} was used for bias subtraction, scattered light and cosmic ray removal (blue channel), flat fielding, sky subtraction (blue channel), wavelength calibration, cube assembly, differential atmospheric refraction correction, and flux calibration. Twilight flats were used for the blue channel and dome flats for the red. Flux calibration used the flux standard star, BD+26 2606, observed in adjacent exposures. For the red channel, \texttt{KCWIKit} was used to perform sigma-clipping-based cosmic ray rejection and PCA-based sky subtraction following Ref. \cite{soto16}. Reduced cubes from individual exposures were aligned, resampled onto a common $0.3\arcsec \times 0.3\arcsec$ grid, and combined using \texttt{KCWIKit}.

For the reduced data, we performed pixel-by-pixel spectral fitting focused on the H$\alpha$ region, covering a wavelength range of 6400--6700\,\AA. 
We first developed a pipeline to identify the presence of a broad H$\alpha$ component by applying a flux-based threshold, supplemented by careful visual inspection. 
For spectra that satisfy this criterion, we carried out multi-Gaussian fitting that includes the narrow components of [N\,\textsc{ii}] $\lambda\lambda6548,6583$ as well as narrow and broad H$\alpha$, together with a linear function to model the local continuum. 
For spectra in which no broad component was detected, we performed multi-Gaussian fitting that includes only the narrow components of [N\,\textsc{ii}] $\lambda\lambda6548,6583$ and narrow H$\alpha$, again using a linear function to model the local continuum.
The resulting two-dimensional map of the full width at half maximum (FWHM) of the H$\alpha$ line is shown in Fig.~\ref{fig:spec_rep}(b); where a broad component is detected, the FWHM of the broad component is displayed; otherwise, the FWHM of the narrow component is shown. 
The two-dimensional velocity map traced by the narrow H$\alpha$ component, corrected for the systemic redshift, is shown in Fig.~\ref{fig:spec_rep}(c). 
For the two nuclei corresponding to pixels with detected broad H$\alpha$ emission, we extracted their full optical spectra, which are presented in Fig.~\ref{fig:spec_rep}(d).
The spectra were corrected for foreground reddening taken from \cite{1998ApJ...500..525S}, assuming a CCM extinction law \cite{1989ApJ...345..245C}.

The extracted spectra of both nuclei from KCWI exhibit significant telluric features that may affect the region of interest. To enable detailed spectral analysis, we corrected the one-dimensional target spectra for telluric absorption using observed standard stars. This was done by flux-calibrating the standard star spectra, which include telluric lines, and dividing them by a telluric-free template of the same star to derive a normalized telluric absorption model. The resulting telluric model was then applied to remove the telluric features from the target spectra. Note that the spectra shown in Fig.~\ref{fig:spec_rep}(d) have been corrected for telluric features.

\paragraph*{\rm{\textbf{Multiwavelength data}}} 
J0933+2114 has been observed by both X-ray missions and radio surveys.

In the X-ray band, J0933+2114 has been observed by \textit{ROSAT}, \textit{XMM-Newton}, and \textit{eROSITA}.  
For \textit{ROSAT}, the target was observed between 1 and 2 November 1990, with a total exposure time of 418~s \cite{1999A&A...349..389V}. 
The count rate was $0.053 \pm 0.014$~ct~s$^{-1}$ in the 0.1--2.4~keV range, corresponding to a 0.2--12~keV flux of $(1.74 \pm 0.46) \times 10^{-12}$~erg\,s$^{-1}$\,cm$^{-2}$.  
For \textit{XMM-Newton}, the source was observed in slew-mode with typical exposure times of 3--8~s on 5 November 2006, 2 November 2020, 7 November 2021, and 25 October 2022 \cite{2008A&A...480..611S}. We measured its 0.2--12~keV fluxes in a $60^{\prime\prime}$ radius region, obtaining $(4.15 \pm 1.26) \times 10^{-12}$, $(1.64 \pm 0.85) \times 10^{-12}$, an upper limit of $3.68 \times 10^{-12}$, and $(0.62 \pm 0.59) \times 10^{-12}$~erg\,s$^{-1}$\,cm$^{-2}$, respectively.  
For \textit{eROSITA}, the source was observed between  6 and 11 May 2020, with a total exposure time of 76~s \cite{2024A&A...682A..34M}.  
The count rate was $0.354 \pm 0.073$~ct~s$^{-1}$ in the 0.2--2.3~keV range, corresponding to a 0.2--12~keV flux of $(0.91 \pm 0.19) \times 10^{-12}$~erg\,s$^{-1}$\,cm$^{-2}$.  
All fluxes were estimated using WebPIMMS\footnote{\url{https://heasarc.gsfc.nasa.gov/cgi-bin/Tools/w3pimms/w3pimms.pl}}, assuming a power-law spectrum with photon index $\Gamma = 1.7$ and an absorbing column density of $N_{\rm H} = 3 \times 10^{20}$~cm$^{-2}$, derived from the HI4PI survey \cite{2016A&A...594A.116H}.
In conclusion, the total flux is approximately $10^{-12}$~erg\,s$^{-1}$\,cm$^{-2}$ and may originate from both nuclei, owing to the limited spatial resolution of these surveys.

In the radio band, it was first detected by the FIRST survey \cite{2015ApJ...801...26H} at 1.4\,GHz on 25 September 1998, with a total flux density of $2.80 \pm 0.15$\,mJy. Owing to the limited spatial resolution of FIRST, the two nuclei cannot be resolved, and the measured flux represents the combined emission from both components.
J0933+2114 was later observed three times by the VLASS survey \cite{2020PASP..132c5001L} at 3\,GHz, on 22 April 2019, 16 November 2021, and 20 August 2024. The image quality of the first two epochs is slightly inferior to that of the third, and only the 2024 epoch clearly resolves both nuclei. Applying \texttt{PyBDSF} to all three VLASS images yields integrated flux densities of $4.00 \pm 0.89$\,mJy and $3.70 \pm 0.59$\,mJy for the unresolved system in the first two epochs. In the 2024 epoch, the two nuclei are separately detected, with flux densities of $1.65 \pm 0.64$\,mJy for J0933+2114NE and $1.03 \pm 0.51$\,mJy for J0933+2114SW.
J0933+2114 was also observed by the RACS  \cite{2020PASA...37...48M}. The source was well observed at 0.887\,GHz on 22 April 2019 and 27 March 2022, at 1.367\,GHz on 4 January 2021 and 21 October 2024, and at 1.655\,GHz on 29 December 2021.
Flux densities were extracted by fitting a single Gaussian component to the archived images using \textsc{imfit} in CASA v6.6 \cite{2022PASP..134k4501C}. Owing to the limited spatial resolution of ASKAP, the two nuclei cannot be resolved and are therefore treated as a single source in the fitting procedure.
The resulting flux densities are $6.74 \pm 1.21$\,mJy at 0.887\,GHz (weighted mean of two epochs), $4.59 \pm 1.82$\,mJy at 1.367\,GHz (weighted mean of two epochs), and $3.65 \pm 1.23$\,mJy at 1.655\,GHz.
Combining the RACS measurements with VLASS flux densities yields a radio spectral index in the range $\alpha_{\rm r} \simeq -0.68$ to $-0.90$ for J0933+2114, where the measured emission includes contributions from both nuclei and $F_\nu \propto \nu^{\alpha_{\rm r}}$. The spread in the derived spectral index mainly reflects the relatively large flux differences among the three VLASS 3\,GHz epochs.

\subsubsection*{\rm{\textbf{Lomb-Scargle periodogram}}} \label{sec:gLS} 

To examine whether the light curve shows strong periodic variability, we employed the Lomb-Scargle (LS) periodogram~\cite{Lomb1976, Scargle1982}, which is widely used for periodicity detection in unevenly sampled data. In our analysis, we utilized the generalized Lomb-Scargle (GLS) periodogram~\cite{Zechmeister2009} implemented in the \texttt{pyastronomy}~\footnote{\url{https://pyastronomy.readthedocs.io/en/latest/index.html}} package, which improves upon the standard LS periodogram through explicit inclusion of a flux offset and data weights.

\begin{figure*}
    \centering
    \includegraphics[width=\linewidth]{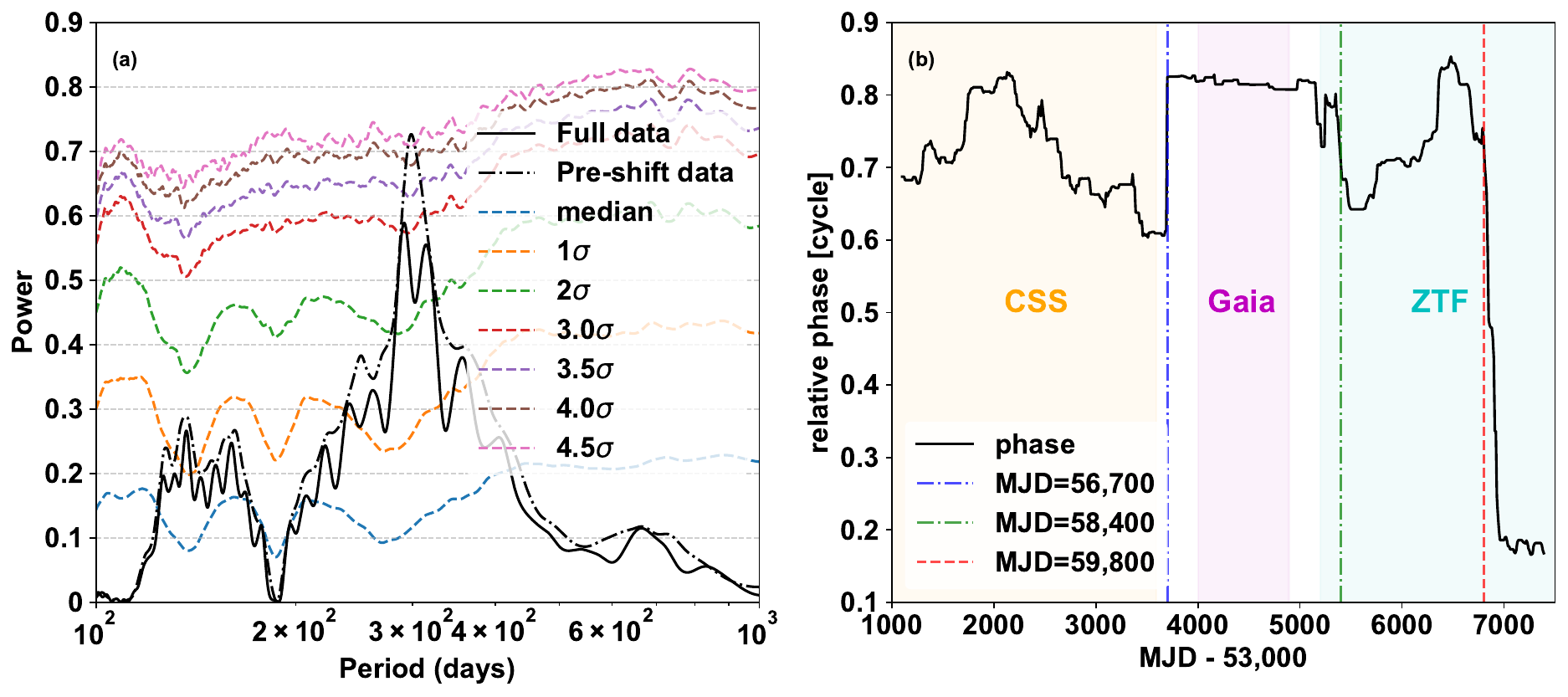}
    \caption{Evidence for a sudden phase shift in J0933+2114NE. (a) Periodogram showing double-peaked structure at $\sim 300$ days. Red noise profile (dashed) corresponds to the single DRW model without accounting for a phase shift (see model 2 in \textit{DRW analysis} Section). For comparison, the periodogram for the data before MJD~59{,}590 is shown as a black dash-dot line. (b) Phase evolution relative to MJD 57565. The black curve traces the phase evolution, with blue/green dash-dotted lines indicating spurious shifts from CSS-\textit{Gaia} and \textit{Gaia}-ZTF photometric inconsistencies. The red dashed line marks the significant nearly half-cycle phase shift at MJD $\sim$ 59800. The orange, purple, and cyan areas show the data coverage of CSS, \textit{Gaia}, and ZTF, respectively.}
    \label{fig:phase}
\end{figure*}

A standard periodogram reveals a double-peaked structure near a period of $\sim 300$ days (Fig.~\ref{fig:phase}a online) for J0933+2114NE. To further investigate this feature, we track the temporal evolution of the phase. For each reference epoch $t_{\mathrm{ph}}$, we determine the best-fitting phase at a fixed period of $P = 298$ days\footnote{Similar results are obtained for other choices of the period close to 300 days.}, using data within a sliding window of $[t_{\mathrm{ph}}-500,\, t_{\mathrm{ph}}+500]$ days. The resulting phase trajectory (Fig.~\ref{fig:phase}b) shows a pronounced discontinuity at $\simeq$ MJD~59{,}800. In contrast, the much weaker phase jumps at $\simeq$ MJD~56{,}700 and $\simeq$ MJD~58{,}400 are likely artefacts arising from data gaps and photometric system offsets between CSS/\textit{Gaia} and \textit{Gaia}/ZTF, respectively.
We precisely determine the epoch of the phase shift using the MCMC sampler \texttt{emcee}\footnote{\url{https://emcee.readthedocs.io/en/stable/}}~\cite{Foreman-Mackey2013}, yielding a nearly half-cycle shift at MJD~59{,}590. After accounting for this shift, the GLS periodogram reveals a highly significant periodicity of $P = 299.05$ days (Fig.~\ref{fig:lc}f).
When only the data before MJD~59{,}140 are considered, the periodogram shows a substantially more significant peak than the double-peaked structure obtained from the full light curve, consistent with the reduced phase coherence after the phase shift (Fig.~\ref{fig:phase}a online).
Strictly speaking, the half-cycle phase reversal does not occur instantaneously. The bottom of the V-shaped light curve represents a finite transition stage lasting approximately two years, during which the two black holes contribute comparable amounts of emission and their antiphased Doppler modulations largely cancel, causing the periodic signal to become weakest or even temporarily undetectable. Because the observational sampling is sparse during this interval, the detailed evolution of the transition cannot be tightly constrained. We therefore approximate this finite-duration transition as an instantaneous switch between the two limiting states dominated by the two black holes, respectively, throughout our analysis. A more detailed treatment of the transition is presented in the section \textit{Physical origin of periodic flux modulation, phase shift, and long-term trends}.

The robustness of both the periodic signal and the phase shift is examined in the next section through detailed light-curve modeling. Prior to this analysis, we remove long-term trends from the \textit{Gaia} (linear) and ZTF (quadratic) light curves, which may reflect secular variations in the accretion rate (see discussion in \textit{Physical origin of periodic flux modulation, phase shift, and long-term trends}). 
We also tested polynomial functions of different orders to model the long-term trends and found that the derived periodic parameters and phase-folded light curves remain essentially unchanged. We therefore adopt the lowest-order polynomial that adequately describes the long-term variation, minimizing unnecessary model complexity and the risk of absorbing the intrinsic periodic signal.
The detrended light curves are then modeled with an additional sinusoidal component at the fixed period determined above. For the ZTF $g$- and $r$-band data, independent detrending parameters are applied before and after the phase-shift epoch.

\begin{figure*}
    \centering
    \includegraphics[width=\linewidth]{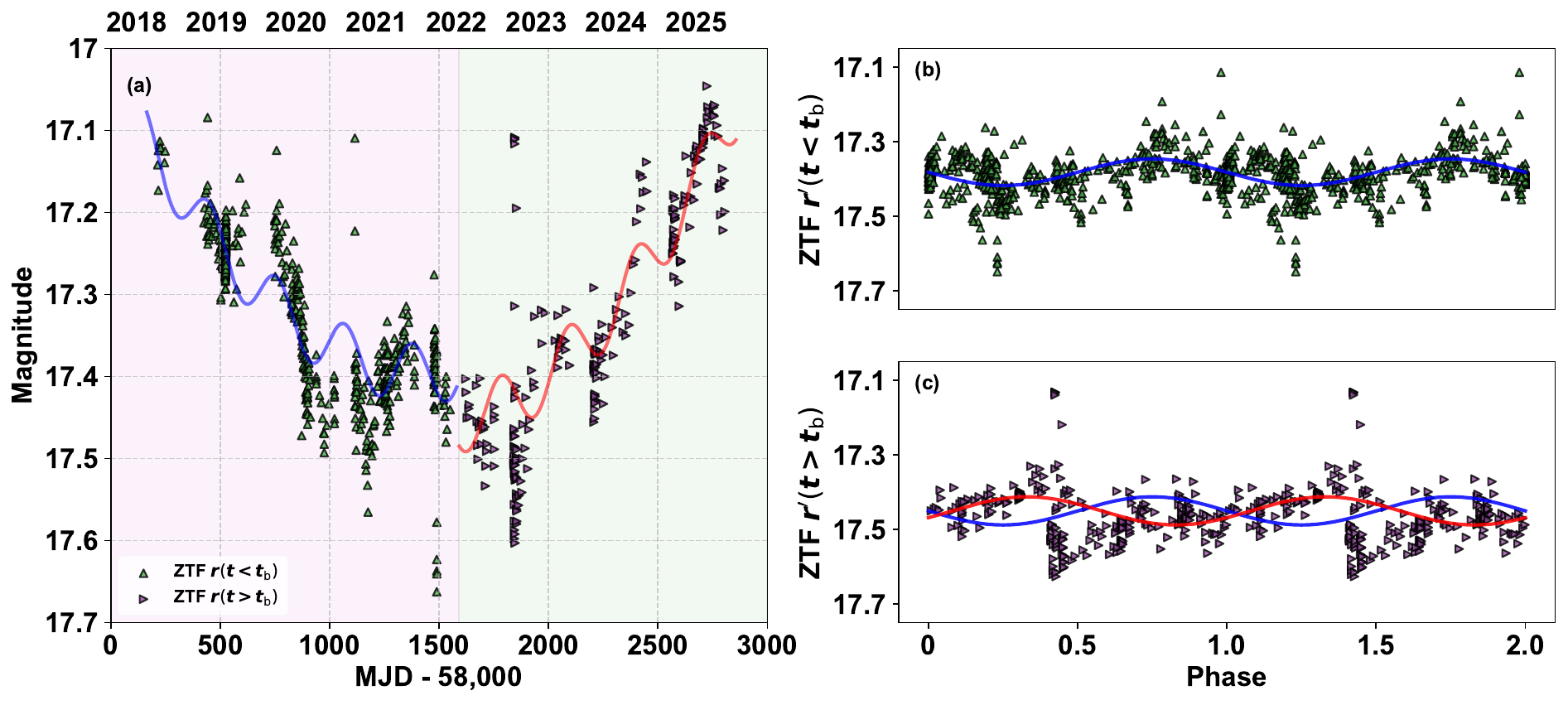}
    \caption{Light curve decomposition of ZTF $r$. \textit{Left}: Composite ZTF $r$ light curve of J0933+2114NE. Blue/red curves show best-fit trend+sine models; purple/green shading denotes pre/post-shift segments. \textit{Right}: Phase-folded light curves for each segment. The blue line in the lower-right panel shows the phase prediction from the pre-shift solution, highlighting a significant deviation.}
    \label{fig:lcr}
\end{figure*}

Table~\ref{table:detre} (online) lists the corresponding detrending parameters. The resulting best-fitting amplitudes are $0.031$~mag for the CSS data, $0.095$~mag for \textit{Gaia}, and $0.073$~mag in the ZTF $g$-band before the phase shift, increasing to $0.099$~mag afterwards (Fig.~\ref{fig:lc}b--e). The ZTF $r$-band data show a consistent phase shift at $\sim$MJD~59{,}590 (Fig.~\ref{fig:lcr} online), with best-fitting amplitudes of $0.036$~mag before the phase shift and $0.038$~mag afterwards, providing further support for the reality of the phase shift.

Here we note that the smaller amplitude measured in the CSS $V$-band is expected because the CSS photometry suffers from stronger flux dilution. Owing to its larger pixel scale and typical seeing, CSS does not resolve the J0933+2114NE nucleus from the host galaxy and the J0933+2114SW nucleus. The additional host-galaxy contribution, together with possible flux from the J0933+2114SW nucleus that is not modulated with the same phase as the J0933+2114NE nucleus, reduces the observed fractional variability amplitude. Therefore, the relatively small CSS $V$-band amplitude does not indicate inefficient Doppler boosting, but mainly reflects stronger host and companion-nucleus dilution in the lower-resolution CSS data. In contrast, the \textit{Gaia} and ZTF photometry have better effective spatial resolution and are more strongly weighted toward the NE nucleus, so the dilution effect is much weaker and the measured variability amplitudes more closely reflect the intrinsic modulation of the J0933+2114NE component.


\begin{table}
\centering
\caption{Detrending parameters for \textit{Gaia} and ZTF light curves.}
\begin{tabular}{cccc} \\\hline
Dataset & Offset [mag] & $k_1$ [mag~day$^{-1}$] & $k_2$ [mag~day$^{-2}$] \\ \hline
\textit{Gaia} $G$ & 17.586 & $2.75 \times 10^{-4}$ & -- \\
ZTF $g$ (pre-shift) & 17.899 & $1.96 \times 10^{-4}$ & $-2.45 \times 10^{-7}$ \\
ZTF $g$ (post-shift) & 18.005 & $2.92 \times 10^{-5}$ & $-2.15 \times 10^{-7}$ \\
ZTF $r$ (pre-shift) & 17.382 & $1.00 \times 10^{-4}$ & $-1.75 \times 10^{-7}$ \\
ZTF $r$ (post-shift) & 17.450 & $9.47 \times 10^{-5}$ & $-1.86 \times 10^{-7}$ \\ \hline\\
\end{tabular}
\\\textit{Note}: The long-term trend is calculated as $m_\mathrm{tr} =m_\mathrm{off} +k_1 (t-t_\mathrm{Gaia})$ for \textit{Gaia} $G$, and $m_\mathrm{tr} =m_\mathrm{off} +k_1 (t-t_\mathrm{ZTF}) +k_2 (t-t_\mathrm{ZTF})^2$ for ZTF dataset. Here, $m_\mathrm{off}$ is the offset, $t_\mathrm{Gaia}$ = MJD 57565, and $t_\mathrm{ZTF}$ = MJD 59157.
\label{table:detre}
\end{table}

Standard LS periodograms are optimized for sinusoidal signals and are therefore less sensitive to non-sinusoidal quasiperiodic variability~\cite{Lin2025}. The long-term trends in the light curve may be driven by the evolution of the disk accretion rate in J0933+2114NE (see \textit{Physical origin of periodic flux modulation, phase shift, and long-term trends}). In addition, some localized irregular features may arise from data processing.
Since these features are not explicitly accounted for in our power spectrum calculation, the measured periodogram peak likely represents a conservative lower limit on the true periodic power.

\subsubsection*{\rm{\textbf{DRW analysis}}} \label{sec:DRW} 

AGN variability can be roughly described by a Gaussian first-order continuous autoregressive model (CAR(1),~\cite{Kelly2009}), also known as a damped random walk (DRW,~\cite{MacLeod2010}) or an Ornstein-Uhlenbeck process. Hereafter, we use the term DRW to denote this process. The likelihood function for the DRW process can be represented as:
\begin{equation}
\mathcal{L} \varpropto \vert C\vert^{-\frac{1}{2}}\exp\left[-\frac{1}{2}\sum_{i, j}(X_i-m)(C^{-1})_{ij}(X_j-m)\right]\ \text{,}
\label{eq:lf}
\end{equation}
where $X_i$ represents the flux of the data point $i$, and $m$ is the long-term mean of the light curve. The covariance matrix $C$ is given by:
\begin{equation}
C_{ij} = \delta_{ij}\sigma_i^2 + \sigma^2\exp\left(-\frac{\left|t_i-t_j\right|}{\tau}\right)\ \text{,}
\label{eq:cov}
\end{equation}
where $\sigma_i$ is the error of the data point $i$, $\delta_{ij}$ is the Kronecker delta, $\sigma$ is the variability amplitude, and $\tau$ is the characteristic damping timescale. In our analysis, we set a uniform prior for the logarithm of the parameters $\sigma$ and $\tau$, as well as a uniform prior for $m$.

\begin{figure*}
    \centering
    \includegraphics[width=\linewidth]{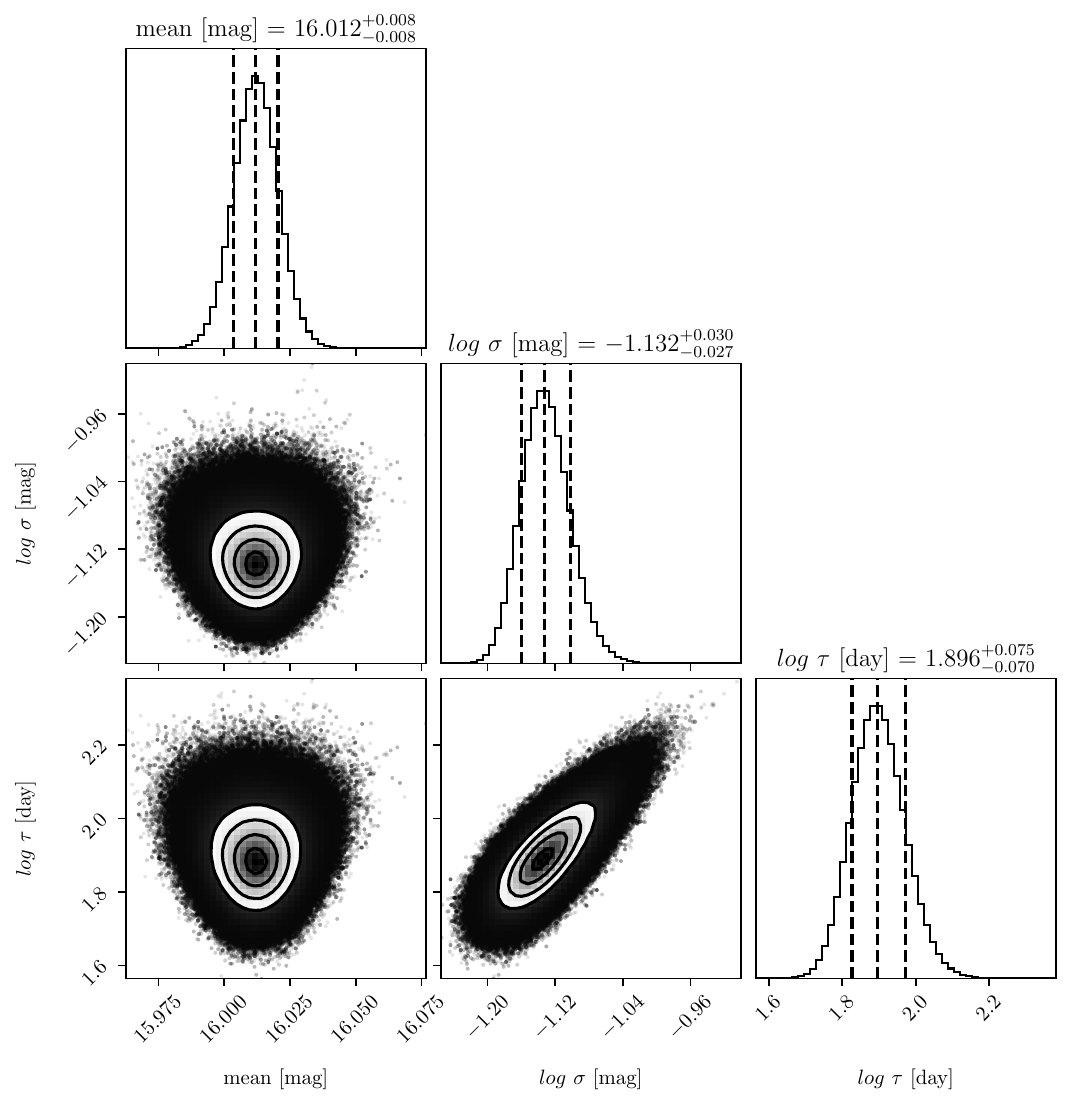}
    \caption{The DRW parameter distributions of the light curve of J0933+2114NE. Shown are the long-term mean ($m$), the logarithm of the variability amplitude ($\log \sigma$), and the logarithm of the damping timescale ($\log \tau$).}
    \label{fig:drw}
\end{figure*}

We then assess whether the light curve (after subtraction of the long-term trend determined above) of J0933+2114NE is purely driven by stochastic variability or also exhibits a sinusoidal modulation accompanied by a sudden phase shift. To do so, we adopt the Bayesian Information Criterion (BIC), defined as
\begin{equation}
\mathrm{BIC} = -2\ln\mathcal{L} + k \ln N \text{,}
\label{bic}
\end{equation}
where $\mathcal{L}$ is the likelihood function, $k$ is the number of free model parameters, and $N$ is the number of data points. Lower BIC values indicate a better balance between model fit and complexity, with a difference $\Delta \mathrm{BIC} > 10$ generally considered strong evidence in favor of the model with the lower BIC.

We then compare four models:
\begin{enumerate}
    \item Pure DRW process;
    \item DRW + sinusoidal signal;
    \item DRW + sinusoidal signal with an arbitrary phase shift at MJD 59{,}590;
    \item DRW + sinusoidal signal with a half-cycle phase shift at MJD 59{,}590.
\end{enumerate}
For Models 2--4, the mean $m$ in Eq.~\ref{eq:lf} is replaced by the signal model $S_i = m + A\sin[2\pi(t_i - t_0)/P_0]$, where the second term represents the sinusoidal component.
The period $P_0$ is fixed at $299.05$~days, as determined above.
The MCMC sampler \texttt{emcee}~\cite{Foreman-Mackey2013} is used to construct posterior samples of the model parameters. As an example, the corner plots for Model 1 (pure DRW) are shown in Fig.~\ref{fig:drw} (online), demonstrating that all parameters are well constrained.

\begin{figure*}
    \centering
    \includegraphics[width=\linewidth]{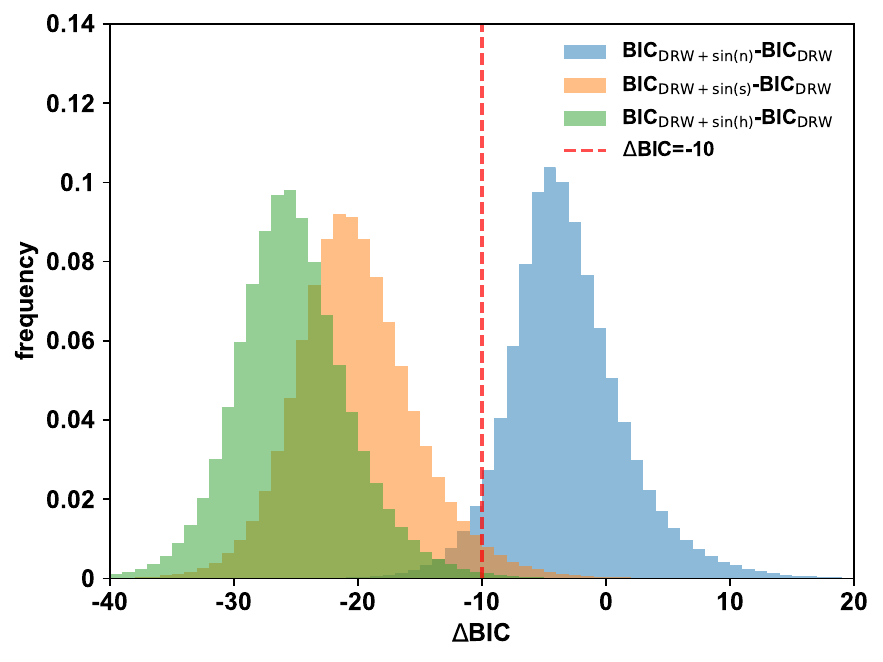}
    \caption{Model comparison via Bayesian Information Criterion (BIC). $\Delta$BIC values relative to the pure DRW model: DRW+sinusoid without phase shift (blue), DRW+sinusoid with phase shift (orange) and DRW+sinusoid with half-cycle phase shift (green). The sinusoid with phase shift model is strongly favored ($\Delta\mathrm{BIC} <-10$).}
    \label{fig:bic}
\end{figure*}

The resulting $\Delta$BIC values (Fig.~\ref{fig:bic} online) show that Model 2 ($\Delta$BIC $= -3.2$) is mildly preferred over Model 1, whereas Model 3 ($\Delta$BIC $= -20.2$) provides a markedly better fit ($\Delta\mathrm{BIC} < -10$), confirming the presence of both a sinusoidal component and a phase shift. Model 4 ($\Delta$BIC $= -25.2$) is favored over Model 3, suggesting that a half-period phase shift may better describe the observed behavior.

\begin{figure*}
    \centering
    \includegraphics[width=\linewidth]{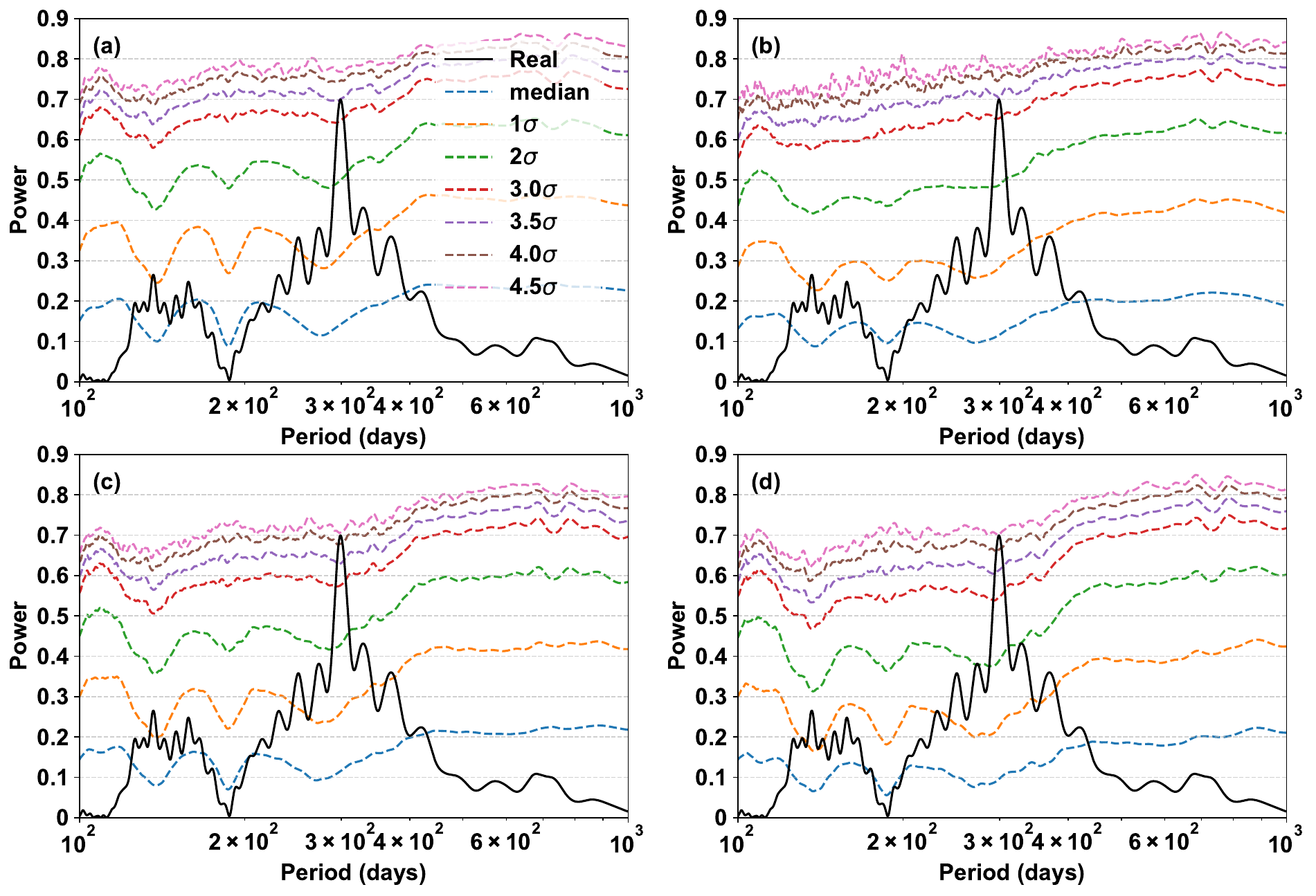}
    \caption{Periodograms (solid) with red noise profiles (dashed) from different strategies. (a) Pre-shift data only; (b) Single DRW with phase shift; (c) Single DRW without shift; (d) Two-component DRW without shift.}
    \label{fig:per-add}
\end{figure*}

Moreover, the DRW model is adopted to represent the red noise, allowing us to assess the significance of the power peak identified in the GLS analysis above. 
To this end, we implement three strategies to characterize the red noise:
\begin{enumerate}
    \item \textit{Pre-shift data}: using only observations prior to the phase shift;
    \item \textit{Single DRW}: modeling the entire light curve as a single DRW process (with or without accounting for a phase shift in generating mock light curves);
    \item \textit{Two-component DRW}: modeling the pre-shift and post-shift segments with independent DRW parameters (with or without accounting for a phase shift in generating mock light curves).
\end{enumerate}
For each strategy, we generate simulated light curves by sampling parameters from the posterior distributions and applying the observational cadence and measurement errors. Strategies without phase shifts produce $10^8$ mock light curves each, whereas those including a phase shift generate $2\times10^7$ mock light curves due to computational constraints. For the phase-shift model, the phase shift is incorporated into the red-noise component by allowing both its location and phase offset to vary freely for each mock light curve. This enables the model to reach the maximum red-noise level and thus provides a conservative reference for significance estimation. The need to explore this expanded parameter space for every realization is also what makes the phase-shift model significantly more computationally expensive. The red noise spectrum for the Two-component DRW with phase shift, which we adopt as our preferred model, is shown in Fig.~\ref{fig:lc}f, while the power spectra for the other four strategies are presented in Fig.~\ref{fig:per-add} (online). 

To evaluate the significance of the periodic signal, we compare the observed GLS periodogram with an ensemble of periodograms generated from the simulated DRW light curves over the full searched frequency range. At each frequency, the distribution of powers from the mock light curves defines the corresponding frequency-dependent significance level. For example, if only 0.135\% of the DRW realizations produce a periodogram power higher than the observed value at a given frequency, the observed power corresponds to a one-sided $3\sigma$ local significance at that frequency.
Regardless of the adopted model, the DRW-based red-noise hypothesis is disfavored at a local significance of at least $3.5\sigma$, reaching $4.0\sigma$ for the preferred two-component DRW model with a phase shift.
We note that our DRW analysis is performed on the detrended light curve, and the detrending primarily affects the low-frequency variability. The long-term trend has a substantially larger amplitude and a much longer characteristic timescale than the $\sim300$-day modulation, and therefore contributes mainly to the low-frequency part of the variability spectrum. Moreover, within the DRW framework, large-amplitude stochastic variations in AGNs tend to be associated with longer correlation timescales \cite{MacLeod2010}, implying that the corresponding red-noise component removed by the detrending is likewise dominated by low-frequency power. Consequently, reasonable changes in the treatment of the long-term trend mainly alter the low-frequency red-noise component and have a much smaller effect on the simulated power distribution around the frequency corresponding to the $\sim300$-day signal. We have explicitly tested the robustness of the periodic feature against uncertainties in the long-term detrending and find that its significance is not substantially affected.

Following Refs.~\cite{2016JInst..11P2010A, 2024MNRAS.52712154C}, we further account for the look-elsewhere effect associated with searching over a broad period range for the preferred two-component DRW model (with a phase shift). Specifically, we generate $4$ million mock light curves and, for each mock light curve, search over the full period range for false-positive features at least as significant as the observed $\sim300$-day peak. After this correction, the significance of the preferred model is reduced from the local value of $\sim4\sigma$ but still remains at the $\sim3\sigma$ level, indicating that the observed periodic feature remains difficult to reproduce with purely stochastic DRW variability even after accounting for the look-elsewhere effect.

\begin{figure*}
    \centering
    \includegraphics[width=\linewidth]{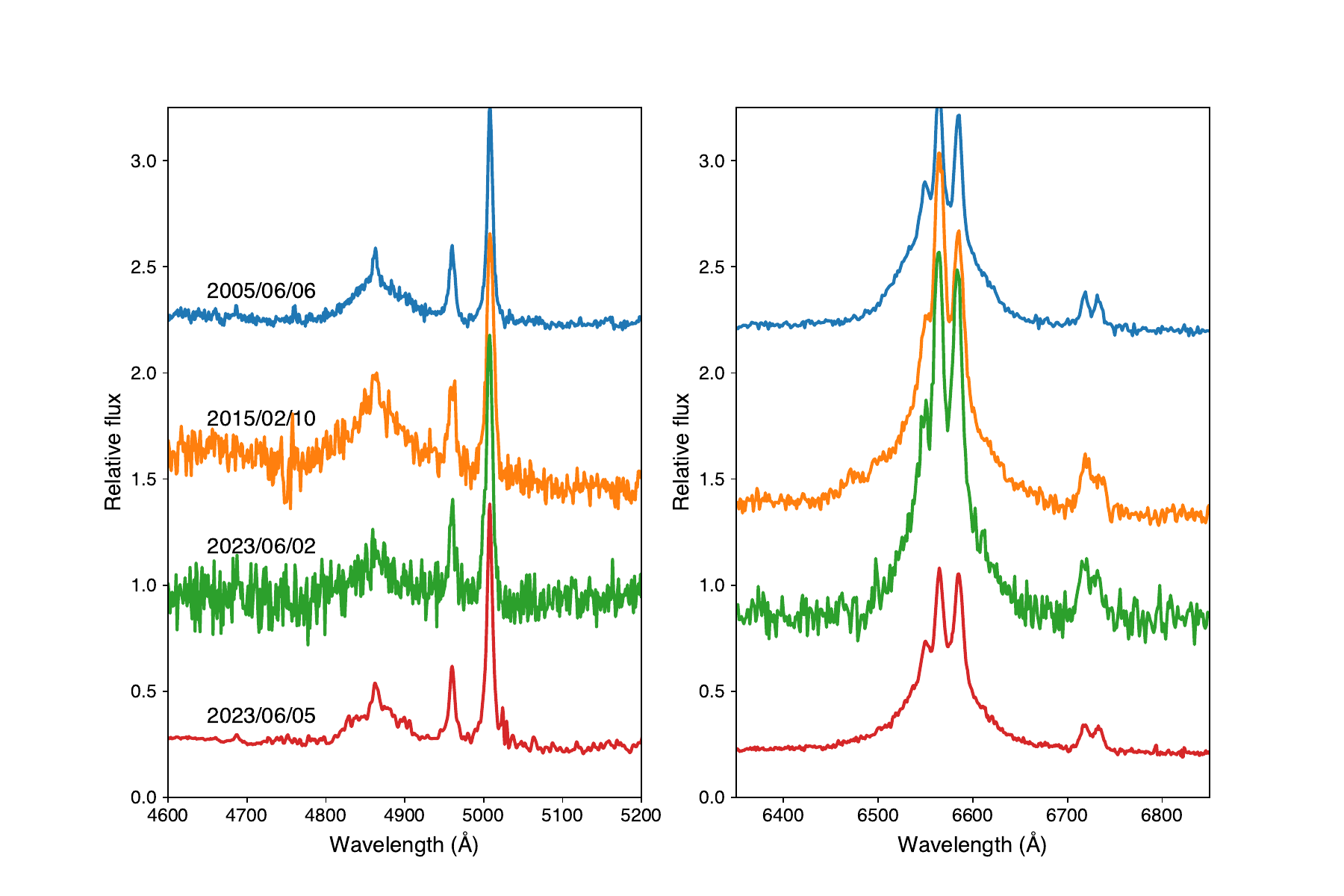}
    \caption{Multi-epoch spectra comparison of J0933+2114NE. Optical spectra obtained at four epochs are shown. The left panels display the H$\beta$ region, while the right panels show the H$\alpha$ region. From top to bottom, the spectra are from 2005 SDSS, 2015 LJT/BFOSC, 2023 LJT/BFOSC, and 2023 Keck/KCWI observations. The emission-line profiles remain broadly consistent across all epochs, showing no significant variations in line profiles.}
\label{fig:spec_vary}
\end{figure*}

Notably, the DRW model is relatively simple and may not fully capture the complexity of actual AGN variability due to degeneracies~\cite{Zu2013}. When using the DRW assumption to calculate false-alarm probabilities, it may not fully account for the red-noise hypothesis. Using different variability models could lead to changes in the results, but these are usually not significant.

\subsubsection*{\rm{\textbf{Spectral analysis}}} \label{sec:Spectral} 

We performed a spectral analysis based on four independent observations of the northeastern nucleus, J0933+2114NE. Fig.~\ref{fig:spec_vary} (online) shows the spectra in the H$\alpha$ and H$\beta$ regions from these epochs. A direct comparison reveals no significant changes in the line profiles over a time span of nearly two decades, indicating spectral stability within the observational uncertainties.

We fitted all four spectra of J0933+2114NE using \textsc{PyQSOFit} \cite{Guo2018} to measure the AGN continuum and emission-line properties. The resulting monochromatic luminosity at 5100~\AA\ and the FWHM of H$\beta$ are listed in Table~\ref{tab:J0933BHmass}. The H$\beta$ FWHM remains consistent across the four epochs within the uncertainties. Among the available data, the KCWI spectrum provides the highest spatial resolution, thereby minimizing contamination from the host galaxy and blending with emission from the southwestern nucleus, J0933+2114SW. We therefore adopt the KCWI-based measurements of J0933+2114NE as the fiducial values for the black hole mass estimate. For consistency, we also apply \textsc{PyQSOFit} to the KCWI spectrum of J0933+2114SW to derive its AGN continuum and emission-line properties for the corresponding black hole mass analysis.

\begin{figure*}
    \centering
    \includegraphics[width=\linewidth]{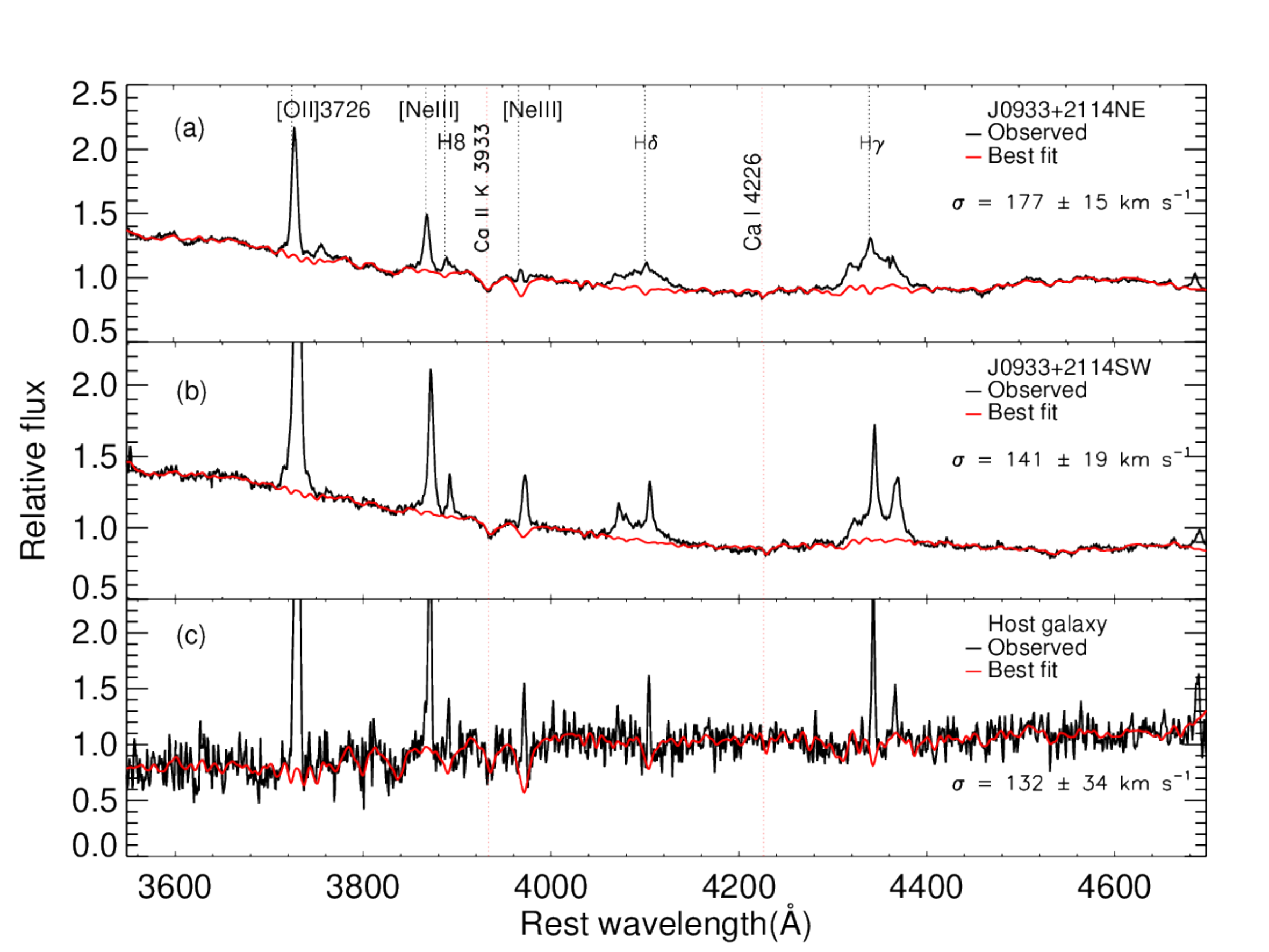}
    \caption{Stellar continuum and absorption-line fitting with pPXF. 
The stellar continuum and absorption features were fitted using the pPXF code with the MILES library over the wavelength range 3550--4700\,\AA\ (relative flux). 
(a) shows the fit for J0933+2114NE, (b) for J0933+2114SW, and (c) for the off-nuclear host galaxy near J0933+2114SW. 
In each panel, black and red solid lines represent the observed and modeled spectra, respectively, and the resulting velocity dispersions are indicated.}
    \label{fig:dispersion}
\end{figure*}

To probe the stellar kinematics of the nuclear bulge regions, we modeled the stellar continuum and absorption features using the penalized Pixel-Fitting (\textsc{pPXF}) method \cite{Cappellari2004, Cappellari2017}, adopting the MILES stellar library \cite{Sanchez2006} as templates (Fig.~\ref{fig:dispersion}). This analysis yields stellar velocity dispersions for both nuclei. In addition, we extracted spectra from regions surrounding the nucleus of J0933+2114SW, representing the background host galaxy (J0933+2114BG), and measured their velocity dispersions for comparison with the nuclear bulge of J0933+2114SW. All results are summarized in Table~\ref{tab:J0933BHmass} (online).

\subsubsection*{\rm{\textbf{Black hole mass estimation}}} \label{sec:BHM}

We estimate the black hole masses of J0933+2114NE and J0933+2114SW using the single-epoch virial method. 
This method relies on the empirical radius--luminosity (R--L) relation (Ref.~\cite{Bentz2013}) between the AGN continuum luminosity at 5100~\AA\ ($L_{5100}$) and the size of the broad-line region (BLR), allowing the black hole mass to be derived from the FWHM of the broad H$\beta$ line and the continuum luminosity at 5100~\AA\ measured from a single spectrum.

For J0933+2114NE, we obtained mass estimates from four spectra taken at different epochs using the calibration of Ref. \cite{Vestergaard2006}. 
The resulting masses span a range of $\log(M_{\mathrm{BH}}/M_{\odot}) \simeq 8.19$--$8.49$. 
The two spectra obtained with the Lijiang 2.4\,m telescope (LJT) have limited signal-to-noise ratios, resulting in large random uncertainties exceeding 0.6~dex. 
In addition, the SDSS spectrum of J0933+2114NE is affected by contamination from the host galaxy and the nearby southwest nucleus (J0933+2114SW) due to the large fiber aperture ($3.0\arcsec$) and seeing limitations. 
Given these issues, we adopt the black hole mass derived from the KCWI spectrum as our fiducial estimate. 
Based on the spectral measurement uncertainties alone, the statistical error in $\log(M_{\mathrm{BH}}/M_{\odot})$ from the KCWI spectrum is 0.23~dex. 
Including the intrinsic scatter of the single-epoch calibration (0.43~dex; \cite{Vestergaard2006}), we adopt
\[
\log(M_{\mathrm{BH}}/M_{\odot}) = 8.19 \pm 0.49
\]
for J0933+2114NE. 
Applying the same procedure to J0933+2114SW, we derive
\[
\log(M_{\mathrm{BH}}/M_{\odot}) = 8.07 \pm 0.52,
\]
where the uncertainty accounts for both measurement error and intrinsic scatter.

As an independent check, we compare these single-epoch masses with predictions from the $M_{\mathrm{BH}}$--$\sigma_*$ relation Ref. \cite{Kormendy2013}, where $\sigma_*$ represents the stellar velocity dispersion of the bulge. 
Adopting the stellar velocity dispersions measured for both nuclear regions, this relation predicts $\log(M_{\mathrm{BH}}/M_{\odot}) = 8.26 \pm 0.29$ for J0933+2114NE and $7.82 \pm 0.29$ for J0933+2114SW. 
For J0933+2114NE, the predicted mass agrees well with the single-epoch estimate. 
In contrast, for J0933+2114SW, the predicted mass is lower than the single-epoch mass by $\sim 0.25$~dex.
We further measured the stellar velocity dispersion from an off-nuclear KCWI spectrum representing the background galaxy around J0933+2114SW using pPXF, obtaining $\sigma_* = 132 \pm 34~\mathrm{km\,s^{-1}}$ (see Table~\ref{tab:J0933BHmass} online). 
This suggests that the nuclear dispersion of J0933+2114SW may be largely dominated by contamination from the surrounding host galaxy, rather than reflecting its intrinsic stellar kinematics. 
Subtracting this contribution implies that the intrinsic bulge dispersion of J0933+2114SW is only $\sim 50 \pm 39~\mathrm{km\,s^{-1}}$, consistent with a bulgeless classification, and thus it significantly deviates from the $M_{\mathrm{BH}}$--$\sigma_*$ relation. 
Possible implications of this deviation are discussed in the following sections.

\begin{table}[htbp]
\centering
\footnotesize
\caption{Spectral measurements for J0933+2114NE, J0933+2114SW and J0933+2114BG}
\label{tab:J0933BHmass}
\setlength{\tabcolsep}{3pt}
\begin{tabular}{@{}lccccccc@{}}
\toprule
Name & Date Obs. & log $L_{5100}$ & FWHM$_{\mathrm{H}\beta}$ & $\log M_{\mathrm{BH}}$ & $\sigma_*$ & Res. & Tel. \\
     &           & (erg s$^{-1}$) & (km s$^{-1}$) & ($M_\odot$) & (km s$^{-1}$) & (\AA) & \\
(1)  & (2)       & (3)            & (4)            & (5)          & (6)          & (7)  & (8) \\
\midrule
J0933+2114NE & 2005-12-09 & $44.162 \pm 0.002$ & $4914.2 \pm 114.0$ & $8.37 \pm 0.10$ & $178 \pm 24$ & 2.8 & SDSS \\
J0933+2114NE & 2015-02-10 & $44.180 \pm 0.011$ & $5230.4 \pm 797.7$ & $8.44 \pm 0.69$ & -- & 8.6 & LJT/YFOSC \\
J0933+2114NE & 2023-06-02 & $44.279 \pm 0.009$ & $5244.1 \pm 964.3$ & $8.49 \pm 0.84$ & -- & 8.6 & LJT/YFOSC \\

\multirow{2}{*}{J0933+2114NE}
 & 2023-06-05 & \multirow{2}{*}{$43.866 \pm 0.012$}
 & \multirow{2}{*}{$4699.3 \pm 268.0$}
 & \multirow{2}{*}{$8.19 \pm 0.23$}
 & \multirow{2}{*}{$177 \pm 15$}
 & \multirow{2}{*}{2.6}
 & \multirow{2}{*}{Keck/KCWI} \\
 & 2023-06-20 &  &  &  &  &  &  \\

\multirow{2}{*}{J0933+2114SW}
 & 2023-06-05 & \multirow{2}{*}{$43.564 \pm 0.020$}
 & \multirow{2}{*}{$4917.5 \pm 342.6$}
 & \multirow{2}{*}{$8.07 \pm 0.30$}
 & \multirow{2}{*}{$141 \pm 19$}
 & \multirow{2}{*}{2.6}
 & \multirow{2}{*}{Keck/KCWI} \\
 & 2023-06-20 &  &  &  &  &  &  \\

\multirow{2}{*}{J0933+2114BG}
 & 2023-06-05 & \multirow{2}{*}{--}
 & \multirow{2}{*}{--}
 & \multirow{2}{*}{--}
 & \multirow{2}{*}{$132 \pm 34$}
 & \multirow{2}{*}{2.6}
 & \multirow{2}{*}{Keck/KCWI} \\
 & 2023-06-20 &  &  &  &  &  &  \\

\bottomrule
\end{tabular}
\\\textit{Note}: 
Columns: 
(1) Object name; 
(2) observation date(s); 
(3) monochromatic luminosity at rest-frame 5100\,\AA\ (flux calibration uncertainties, typically 10--15\%, not included)
(4) FWHM of broad H$\beta$; 
(5) single-epoch black hole mass estimated from H$\beta$ using the calibration of Ref. \cite{Vestergaard2006}; 
(6) stellar velocity dispersion; 
(7) spectral resolution; 
(8) telescope and instrument.
\end{table}

\subsubsection*{\rm{\textbf{Physical origin of periodic flux modulation, phase shift, and long-term trends}}} \label{sec:Phase} 

We explore the physical origin of the periodic flux modulation, the half-cycle phase shift, and the long-term trend observed in J0933+2114NE (see the detailed analysis in the \textit{Lomb-Scargle periodogram} Section).
Our analysis is guided by the premise that the observed stable, sinusoidal periodic modulation most naturally points to an orbital mechanism, for which relativistic Doppler boosting in a binary SMBH system provides a compelling explanation.
Within this context, we first examine Doppler-boosted orbital variability as our primary scenario, and then explicitly test four alternative explanations that do not necessarily rely on this mechanism.
We conclude that Doppler-boosted orbital variability, combined with a switch in the primary accreting black hole, offers the best self-consistent interpretation of the data.

\paragraph*{\rm{\textbf{Primary scenario}}}
\subparagraph*{\rm{\textbf{Doppler-boosted orbital modulation with a change of the primary accreting black hole}}}
Smooth, sinusoidal AGN variability can arise from relativistic Doppler boosting in a binary system, where the orbital motion of an accreting black hole produces substantial line-of-sight velocity variations that drive the observed periodic modulation \cite{2015Natur.525..351D}. 
Typically, this Doppler-boosted signal is dominated by a single, persistently accreting black hole, often the secondary component \cite{2015Natur.525..351D}. 
However, for binaries with mass ratios approaching unity ($q \lesssim 1$), the accretion flow may alternate between the two black holes, causing the dominant Doppler-boosted emitter to switch over time.

We consider a binary black hole system composed of two components with masses $m_1$ and $m_2$. Within the framework of relativistic Doppler boosting, a switch in the primary accreting black hole naturally leads to a phase flip in the observed periodic signal. In such a scenario, the light curve is expected to transition from a declining sinusoidal modulation to an uplifted one with an approximate $\pi$ phase shift (half-cycle), while preserving the same characteristic period. This behaviour is fully consistent with the observed light-curve morphology, as well as with the results of the periodic analysis and Bayesian model comparison described above.

For a single black hole on a circular orbit, the first-order flux variability induced by relativistic Doppler boosting can be written as
\begin{equation}
\frac{\Delta F_\nu}{F_\nu} \simeq (3-\alpha_\nu)\frac{v}{c}\cos\phi\sin i ,
\label{eq:boost_single}
\end{equation}
where $v$ is the orbital velocity of the black hole, $i$ is the inclination angle of the orbital plane with respect to the line of sight ($i=0$ for face-on and $i=\pi/2$ for edge-on), and $\phi$ is the orbital phase. We assume an intrinsic power-law continuum spectrum,
$F_\nu \propto \nu^{\alpha_{\nu}}$,
characterized by a spectral index $\alpha_{\nu}$.

Extending this formalism to a binary system, the combined variability from both black holes can be approximated as
\begin{equation}
\frac{\Delta F_{\nu,1} + \Delta F_{\nu,2}}{F_{\nu,1} + F_{\nu,2}}
\simeq
\frac{F_{\nu,1}(3-\alpha_{\nu,1})v_1 - F_{\nu,2}(3-\alpha_{\nu,2})v_2}
{(F_{\nu,1}+F_{\nu,2})c}
\cos\phi\sin i ,
\end{equation}
which reduces to
\begin{equation}
\frac{\Delta F_{\nu,1} + \Delta F_{\nu,2}}{F_{\nu,1} + F_{\nu,2}}
\simeq
\frac{F_{\nu,1}v_1 - F_{\nu,2}v_2}
{(F_{\nu,1}+F_{\nu,2})c}
(3-\alpha_\nu)\cos\phi\sin i ,
\end{equation}
if both components share the same spectral index,
$\alpha_{\nu,1} = \alpha_{\nu,2} = \alpha_\nu$.
Here, subscripts 1 and 2 refer to the two black hole components.

In this framework, a phase flip of $\uppi$ occurs naturally when the dominant contribution to the Doppler modulation transitions from one black hole to the other, i.e., when the relative importance of the two terms evolves from $F_{\nu,1}v_1 > F_{\nu,2}v_2$ to $F_{\nu,1}v_1 < F_{\nu,2}v_2$. In the limiting case where $F_{\nu,1}v_1 = F_{\nu,2}v_2$, the Doppler-induced periodic variations cancel out.

To quantify this effect, we assume that before the phase shift, the original primary accreting black hole contributes a fraction $f_1$ of the total flux, while after the shift, the new primary contributes a fraction $f_2$. Using the ZTF-$g$ band data, we adopt a spectral index $\alpha_\nu = -1.02$, measured from the SDSS spectrum. This value is primarily constrained by the blue end of the SDSS spectrum, where both the flux calibration and signal-to-noise ratio are better than those of the KCWI spectrum.

\begin{figure*}
\centering
\includegraphics[width=\linewidth]{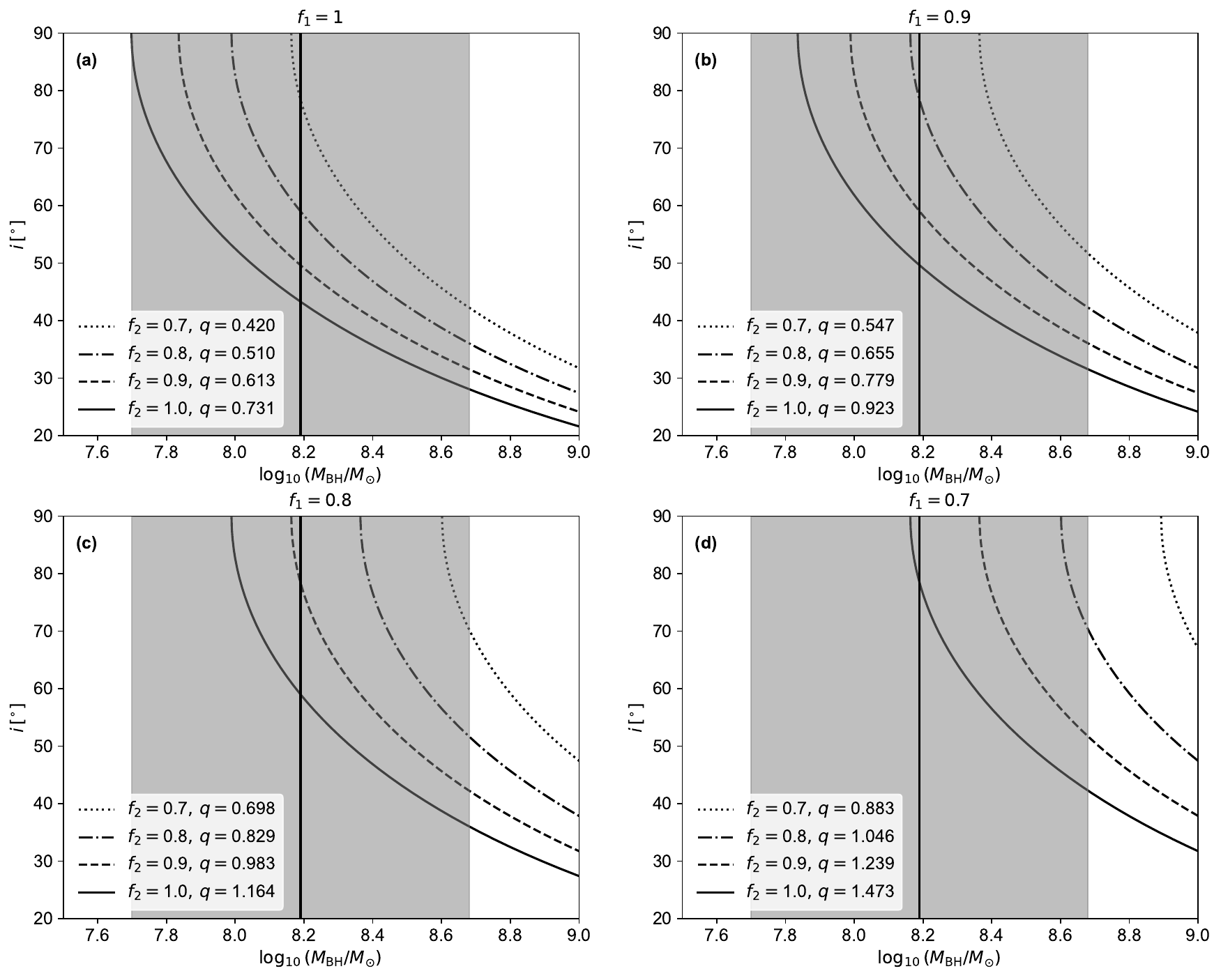}
\caption{Parameter constraints for the relativistic Doppler boosting scenario.
Each panel shows the allowed total mass--inclination combinations for a fixed pre-shift flux fraction $f_1$ from the original primary accreting black hole, with curves indicating different post-shift flux fractions $f_2$ from the new primary accreting black hole. The mass ratio is defined as $q \equiv m_2/m_1$, where $m_1$ and $m_2$ are the rest-frame masses of the original and new primary accreting black holes, respectively. Vertical lines and shaded regions indicate the total black hole mass and its $1\sigma$ uncertainty. Each curve (including dotted, chain-dotted, dashed, and full curves) marks the lower boundaries in the mass–inclination plane allowed by a certain pair of $(f_1,\,f_2)$. For a given mass interval (i.e. the shaded band), the region above each curve represents the allowed solutions.}
\label{fig:boost}
\end{figure*}

With this constraint, we solve for the allowed $M_{\mathrm{BH}}$--$i$ parameter space. The results are shown in Fig.~\ref{fig:boost} (online). By exploring different combinations of
$f_1, f_2 = 0.7, 0.8, 0.9,$ and $1.0$,
we find that for each combination of $(f_1, f_2)$, there exists a corresponding range of mass ratios and inclination angles that can reproduce the observed sinusoidal modulation amplitude. This demonstrates that the Doppler boosting scenario remains viable across a wide range of assumed flux partitions, without requiring fine-tuning.

As an illustrative example, assuming $f_1 = f_2 = 0.9$ and a total black hole mass of $\log(M_{\mathrm{BH}}/M_{\odot}) = 8.19$, the implied mass ratio $q \equiv m_2/m_1$ is 0.779, and inclinations $i \gtrsim 60^\circ$ are permitted. We note that our simplified assumption that all photometric flux originates from the binary neglects minor contributions from the broad-line region and the host galaxy. While this may slightly underconstrain the parameter space, it does not affect the primary conclusions of the analysis.

To further account for the long-term flux evolution along with the observed phase flip, we consider the possibility that the switch in the dominant Doppler modulation is driven by changes in the accretion rates of the two components. We therefore introduce two simple phenomenological models for the flux evolution. The exponential model assumes
\begin{equation}
F_{\nu,i} = a_i e^{b_i (t - t_{\mathrm{ref}})}, \quad i = 1,2,
\end{equation}
while the linear cutout model assumes
\begin{equation}
F_{\nu,i} = \max\!\left[a_i (t - t_{\mathrm{ref}}) + b_i,\, 0\right].
\end{equation}
Here, $t_{\mathrm{ref}} = \mathrm{MJD}\,59600$. The ZTF-$g$ flux is normalized to unity at $\sim$ MJD~60100, which allows a direct comparison with the luminosity inferred from the KCWI spectrum obtained at the same epoch.
We start from the standard relation:
\begin{equation}
L_{\rm bol} = \sum_{i=1}^{2} \eta_i \dot{M}_i c^2,
\end{equation}
where $\eta_i \dot{M}_i$ denotes the mass-energy conversion rate of component $i$. The bolometric luminosity $L_{\rm bol}$ can be estimated from the monochromatic luminosity at 5100~\AA\ using a bolometric correction $L_{\rm bol} = 9.26\, L_{5100}$, adopting the value from Ref.~\cite{2006ApJS..166..470R}.  

Using the normalized ZTF-$g$ flux $F_{\nu,i}$, we then define
\begin{equation}
\eta_i \dot{M}_i = \alpha F_{\nu,i}, \quad i = 1,2,
\end{equation}
where the constant factor $\alpha$ is set by
\begin{equation}
\alpha = \frac{L_{\rm bol}}{c^2}\big|_{\rm MJD\,60100},
\end{equation}
with $L_{\rm bol}$ derived from the measured $L_{5100}$ of J0933+2114NE based on Keck/KCWI observations (see Table~\ref{tab:J0933BHmass} online).

\begin{figure*}
    \centering
    \includegraphics[width=\linewidth]{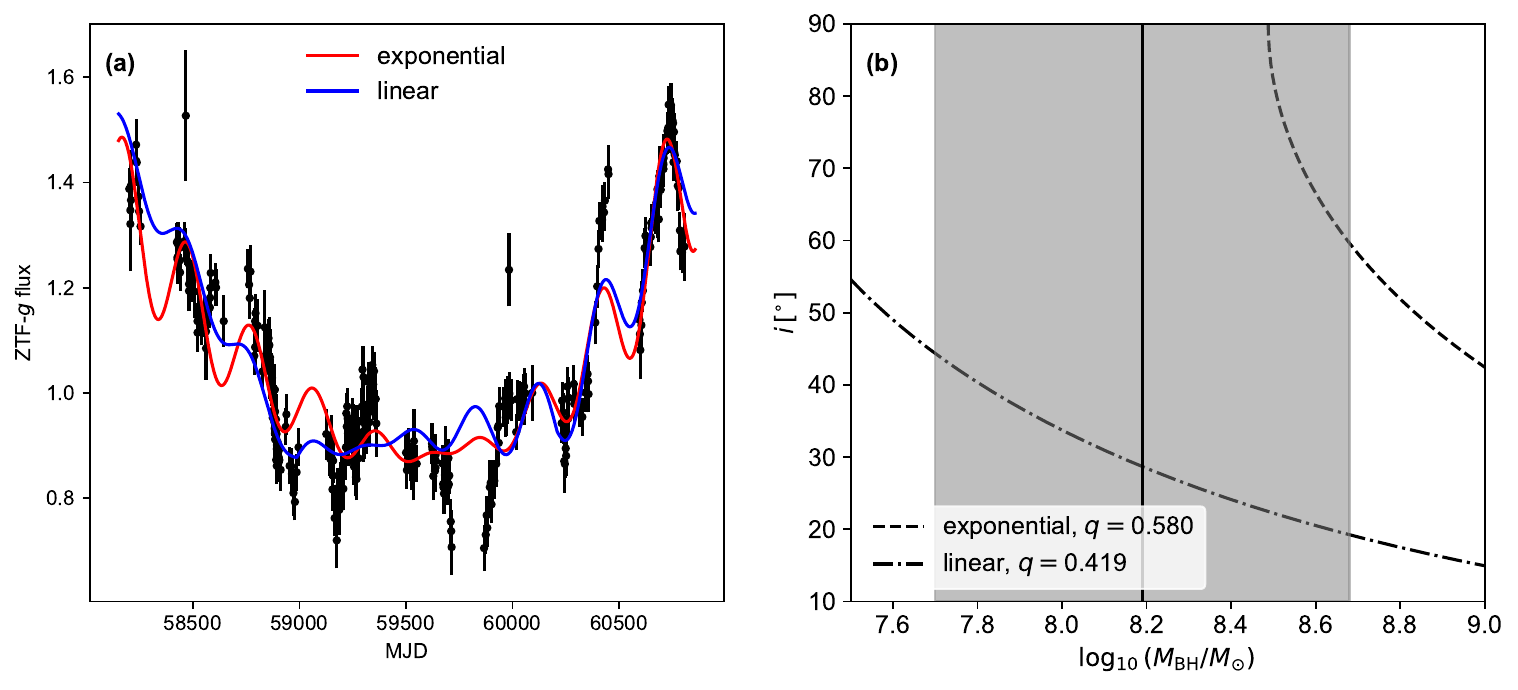}
    \caption{Best-fitting light curves and resulting Doppler boosting parameter constraints for two simple flux evolution models. 
(a) Best-fitting light curves for the exponential (red) and linear (blue) flux evolution models (see detailed description in the \textit{Physical origin of periodic flux modulation, phase shift, and long-term trends} Section).
Error bars show ZTF-$g$ fluxes with $1\sigma$ uncertainties, normalized by the flux around MJD $\sim$60100. 
(b) Doppler boosting parameter constraints for the two models. 
The mass ratio is defined as $q \equiv m_2/m_1$. 
The vertical line and shaded band indicate the total BH mass with $1\sigma$ uncertainty.
The dashed and chain-dotted curves mark the lower boundaries in the mass–inclination plane allowed by the exponential and linear models. For a given mass interval (i.e. the shaded band), the region above each curve represents the allowed solutions.}
    \label{fig:exp_boost}
\end{figure*}

The exponential model yields best-fit parameters
$a_1 = 0.5849$, $b_1 = -5.554\times10^{-4}$,
$a_2 = 0.2985$, and $b_2 = 1.091\times10^{-3}$,
corresponding to fractional amplitudes of 0.1115 and 0.1923 for the two components. The linear model gives
$a_1 = -7.207\times10^{-4}$, $b_1 = 0.4394$,
$a_2 = 7.800\times10^{-4}$, and $b_2 = 0.4778$,
with corresponding fractional amplitudes of 0.0343 and 0.0818. The resulting best-fitting light curves and the associated Doppler boosting constraints are shown in Fig.~\ref{fig:exp_boost}. A schematic overview of the underlying physical picture is provided in Fig.~\ref{fig:BH_LC_interp}.

\clearpage

\begin{figure*}
\centering
\includegraphics[width=\linewidth]{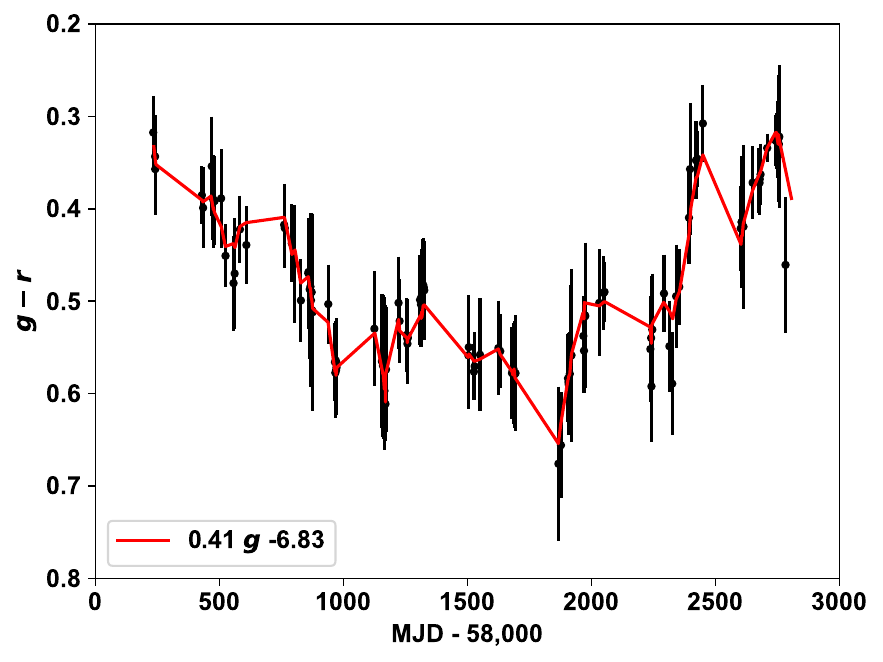}
\caption{The ZTF $g-r$ color variations of J0933+2114NE.
The black dots and error bars denote the ZTF $g-r$ color with 1$\sigma$ error, and the red curve denotes the best-fitting linear relation with the ZTF $g$-band magnitude.}
\label{fig:color}
\end{figure*}

As a further test of this scenario, we investigate the color evolution using the ZTF $g$- and $r$-band data. We bin the light curves in 10-day intervals and calculate the corresponding $g-r$ colors, as shown in Fig.~\ref{fig:color}. The $g-r$ color is approximately linearly correlated with the ZTF $g$-band variation, exhibiting a bluer-when-brighter behavior similar to that observed during changing-look AGN transitions \cite{2026ApJ..1004..121V}. The best-fitting relation, $\lvert\Delta(g-r)\rvert=0.41\lvert\Delta g\rvert$, is in good agreement with the empirical relation $\lvert\Delta(g-r)\rvert=(0.50\pm0.053)\lvert\Delta g\rvert$ reported by Ref.~\cite{2026ApJ..1004..121V}. The color evolution therefore provides additional evidence that the long-term variability is associated with an intrinsic change in the accretion state.  However, it does not by itself demonstrate that one accretion component faded while the other brightened, and future monitoring will be particularly valuable if another transition in the dominance of the two minidisks is captured.

While the specific mechanism responsible for the fading of one accretion subsystem and the brightening of the other remains uncertain, substantial accretion-rate variations on year-long timescales are physically plausible. Such changes are observed in apparently single SMBHs as changing-look AGNs and are also found in numerical simulations of accreting SMBH binaries \cite{DOrazio2013}. 
An analogous switching behavior has also been demonstrated in numerical simulations of binary protostars accreting from a circumbinary disk, where apsidal precession of an eccentric disk changes the geometry of the gas streams and switches preferential accretion between the two components \cite{2016ApJ...827...43M,2023ARA&A..61..517L}. Although the physical scales and accretion regimes differ, these simulations illustrate a plausible circumbinary-disk mechanism by which the relative accretion rates of the two components can evolve and even exchange dominance.
We have also considered variable obscuration by moving dust clouds as an alternative explanation for the V-shaped optical variability. Although such obscuration could produce a bluer-when-brighter trend, it does not naturally account for the coincidence of the phase-shift event with the minimum of the long-term light curve, nor for the observed relationship between the long-term and periodic variability. We therefore favor a phenomenological picture in which variations in the accretion rates of the two black holes drive the long-term photometric and color evolution, while relativistic Doppler boosting produces the periodic modulation; as the relative accretion luminosities evolve and the dominant emitting black hole switches, the Doppler-modulated signal naturally undergoes the observed phase reversal. Although a contribution from variable obscuration cannot be completely excluded, this interpretation provides a coherent and physically plausible framework for explaining both the observed light-curve morphology and the inferred range of system parameters.

Finally, we note that the CSS $V$-band and \textit{Gaia} $G$-band amplitudes are not included in the quantitative Doppler-boosted orbital modeling, although their periodic modulations are consistent with the same interpretation. The modeling relies on the relative changes in amplitude and phase across the phase-shift event, which should be measured within a homogeneous photometric system. Since the CSS, \textit{Gaia}, and ZTF light curves cannot be robustly placed on a common calibrated flux scale because of survey-dependent dilution and calibration effects, their amplitudes are not directly combined in the model.

\paragraph*{\rm{\textbf{Alternative scenarios}}}
We discuss alternative interpretations below, none of which can reproduce the observations of J0933+2114NE.

\subparagraph*{\rm{\textbf{Transient hotspot}}}

A transient hotspot in the inner accretion disk of a single SMBH could, in principle, generate quasi-periodic variability. 
We do not repeat the detailed discussion here, which is already presented in the main text; as discussed, this scenario cannot account for the long-term V-shaped trend or the sudden half-cycle phase flip observed in J0933+2114NE, and is therefore considered untenable.

\subparagraph*{\rm{\textbf{Jet precession}}}
To quantify the radio properties of the AGN, we computed its radio loudness, $R$, defined as the ratio of the rest-frame flux densities at 5\,GHz and 4400\,\AA. The observed Pan-STARRS1 $g$-band magnitude ($g=18.03$\,mag; see analysis in \textit{Host Galaxy Morphology and Structural Decomposition}) was first corrected for Galactic extinction taken from Ref.\cite{1998ApJ...500..525S} assuming $g$-band reddening coefficients from Ref. \cite{2011ApJ...737..103S}, and then $K$-corrected assuming an optical spectral index of $\alpha_{\rm o}=-0.5$. In the radio band, using the measured 3\,GHz flux density of 1.68\,mJy from the VLASS survey for J0933+2114NE, we considered two representative spectral indices: a steep spectrum ($\alpha_{\rm r}=-0.7$) and a flat spectrum ($\alpha_{\rm r}=0.0$). This yields radio loudness values of $R\simeq5.6$ and $R\simeq7.1$ for the steep- and flat-spectrum cases, respectively. Both values are well below the conventional threshold of $R=10$, placing the source firmly in the radio-quiet regime. In such objects, relativistic jets, if present, are typically weak, and any non-thermal jet contribution to the optical emission is expected to be minor, with the optical continuum dominated by thermal emission from the accretion disk \cite{1990A&ARv...2..125B}. 

We note that, although the radio spectral index of J0933+2114NE itself cannot be robustly constrained with the currently available data, both nuclei in this system for which spectral indices can be measured exhibit steep radio spectra, with $\alpha_{\rm r}$ ranging from $-0.68$ to $-0.90$ (see analysis in \textit{Multiwavelength Data}). Such steep-spectrum emission is typically associated with optically thin synchrotron radiation rather than a strongly beamed jet core, which further supports the conclusion that any non-thermal jet contribution to the observed optical variability is likely to be minor.

Taken together, the above analysis strongly disfavors a jet-precession origin for the observed optical periodicity in J0933+2114NE.


\subparagraph*{\rm{\textbf{Precession-Induced Shifted Flare}}}

In this scenario, the observed phase shift could result from a precessing secondary black hole inducing a shifted flare. 
A well-known candidate, OJ287, has been proposed to exhibit such behavior (e.g., Fig.~3 in Ref.~\cite{2024ApJ...968L..17V}), where the secondary's precession temporarily disrupts the light-curve periodicity. 
A similar mechanism might, in principle, operate in J0933+2114NE to produce a phase-shift-like pattern. 
However, J0933+2114NE shows smooth sinusoidal modulation rather than the sharp flares characteristic of OJ287. 
Reproducing both the sinusoidal shape and the long-term trends through precession would require extreme parameters, making this explanation unlikely.

\subparagraph*{\rm{\textbf{Circumbinary disk accretion modulation}}}

Another possible origin of the observed phase shift is special dynamics in a circumbinary disk. 
Hydrodynamical simulations  \cite{DOrazio2013, 2018MNRAS.476.2249T, 2019ApJ...879...76B} showed that a circumbinary disk can develop an unstable overdense lump at the cavity edge, leading to erratic long-term modulations. 
If the long-term modulation period does not exactly match the short-term quasi-periodic binary accretion cycle, a phase shift could in principle arise (e.g., see Fig. 11 of Ref.~\cite{DOrazio2013}). 
However, this accretion-driven mechanism typically produces bursty or sawtooth-like variability~\cite{2014ApJ...783..134F,Duffell2020} rather than the smooth sinusoidal modulation observed in J0933+2114NE. 
Moreover, accretion-driven cycles do not naturally induce a sudden half-cycle phase shift. 
Therefore, while plausible in principle, this scenario appears difficult to reconcile with the observed light-curve morphology.

\subsubsection*{\rm{\textbf{Modeling the geometric structure of BLR of J0933+2114NE}}} \label{sec:BLR}

\begin{figure*}
    \centering
    \includegraphics[scale=0.51]{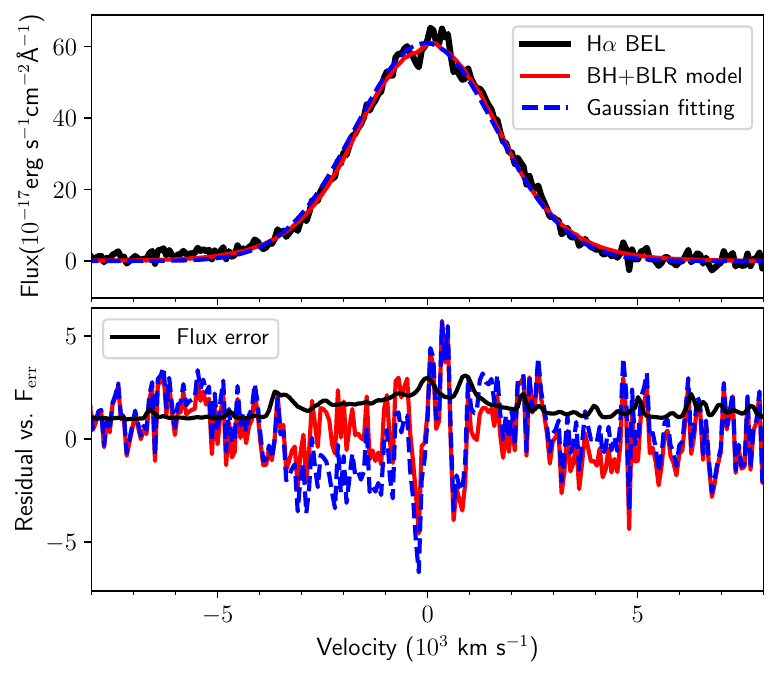}
    \includegraphics[scale=0.26]{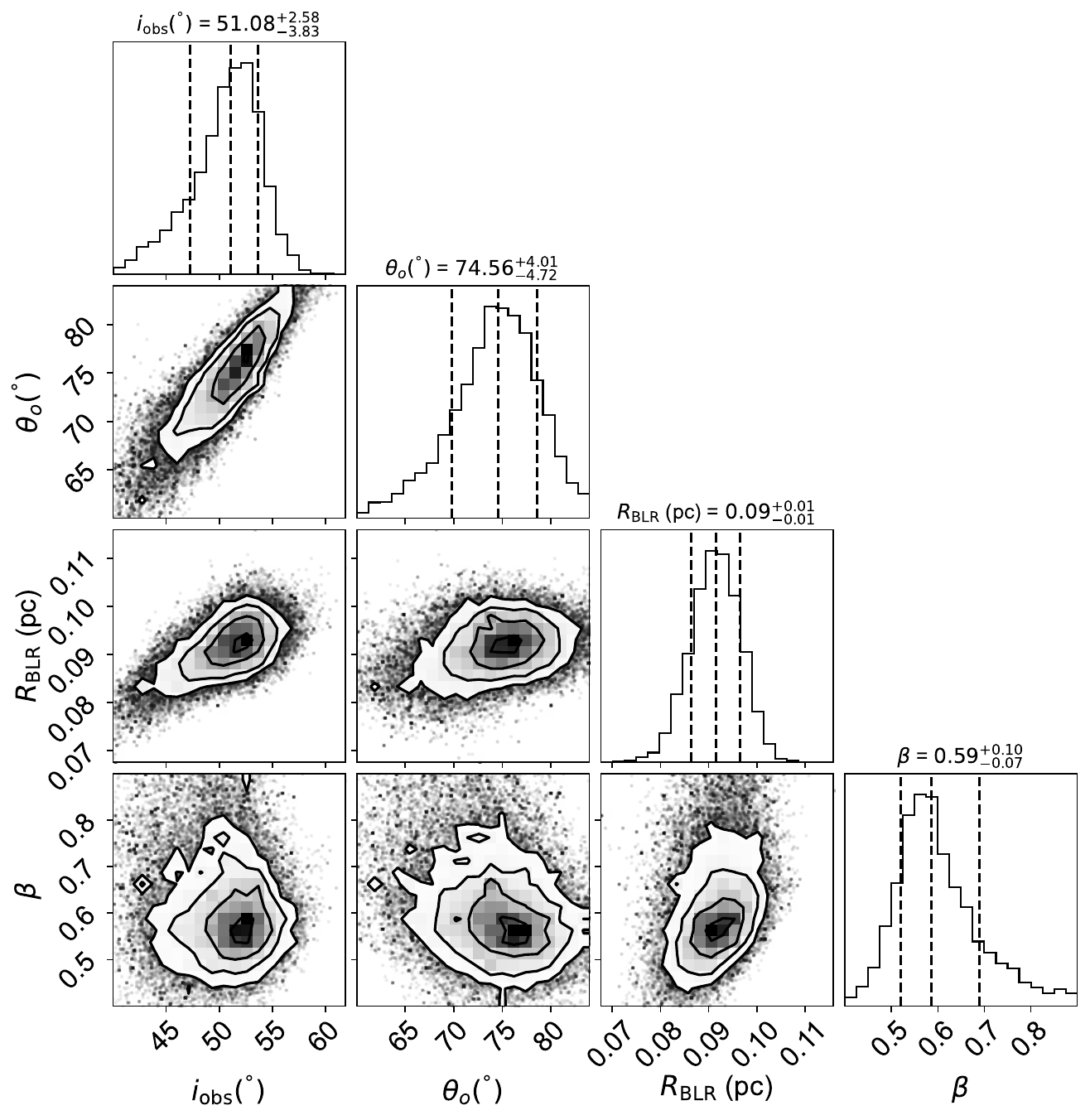}
    \caption{BLR modeling of J0933+2114NE.
    Left panel: The BLR model fit (red) and Gaussian fit (blue) to the H$\alpha$ BEL profile, after subtraction of the narrow components; residuals are shown in the lower subpanel. 
    Right panel: Derived BLR geometric parameters, including the inclination angle ($i_{\rm obs}$), half-opening angle ($\theta_o$), characteristic BLR radius ($R_{\rm BLR}$), and radial shape parameter ($\beta$).}
    \label{fig:blr_modelling}
\end{figure*}


With the estimated black hole mass of J0933+2114NE ($\log(M_{\mathrm{BH}}/M_{\odot}) = 8.19 \pm 0.49$), we model the H$\alpha$ broad emission line (BEL) profile assuming a simplified BLR geometry. 
Specifically, the BLR clouds are taken to follow a shifted $\Gamma$-distribution, with the shape parameter $\beta$ controlling the detailed radial distribution, $\Gamma(\beta^{-2},1)$, as suggested by \cite{Pancoast2014a, Pancoast2014b}. 
As shown in the left panel of Fig.~\ref{fig:blr_modelling} (online), the BEL profile fitted using the \texttt{emcee} sampler \cite{Foreman-Mackey2013} is consistent with a Gaussian fit. 
In addition to the shape parameter, the right panel of Fig.~\ref{fig:blr_modelling} (online) summarizes three key BLR geometry parameters: the inclination angle of the BLR midplane, $i_{\rm obs}=51.08^{+2.58}_{-3.83}$\,deg; the half-opening angle, $\theta_o=74.56^{+4.01}_{-4.72}$\,deg; and the characteristic BLR radius, $0.09^{+0.01}_{-0.01}$\,pc. 
Compared with the BLR geometry of the binary SMBH candidate PG1302-102 ($\theta_o=42.8^{+21.8}_{-14.6}$\,deg; \cite{2021A&A...645A..15S}), the BLR in J0933+2114NE is closer to spherical.
The inferred size places the BLR well outside the binary’s dynamical sphere of influence (see the SMBH separation estimate in the following section) and implies a non-edge-on, nearly spherical BLR geometry, naturally accounting for the stability of the BEL profiles found in the \textit{Spectral Analysis}.

\subsubsection*{\rm{\textbf{Binary separation and gravitational-wave signal}}}
\label{sec:GW}

For a sub-pc SMBH binary, the orbital separation is given by Kepler’s third law,
\begin{equation}
a^3=\frac{G M_{\mathrm{BH}} P^2}{4\pi^2}\ ,
\label{eq:separation}
\end{equation}
where $M_{\mathrm{BH}}$ is the total black hole mass and $P$ is the orbital period. 
Adopting $\log(M_{\mathrm{BH}}/M_{\odot}) = 8.19$ and a rest-frame period of $P = 255$ days, we obtain a binary separation of $a = 2.05 \times 10^{-3}$ pc.

The characteristic gravitational-wave (GW) strain of a circular binary is given by \cite{Robson2019}
\begin{equation}
h_c=\frac{8\pi^{2/3}}{\sqrt{5}}
\frac{(T_{\mathrm{obs}}/P_0)^{1/2}(G\mathcal{M})^{5/3}}
{c^4 (P_0/2)^{7/6}D_L}\ ,
\label{eq:GW}
\end{equation}
where $T_{\mathrm{obs}}$ is the observing time, $P_0$ is the observed orbital period, $\mathcal{M}$ is the chirp mass, and $D_L$ is the luminosity distance.
Assuming $q=0.5$ and an observing time of $T_{\mathrm{obs}}=50$ yr, we obtain a characteristic strain of $h_c = 2.28 \times 10^{-16}$ at a GW frequency of
\[
f_{\mathrm{GW}} = \frac{2}{P_0} = 7.77 \times 10^{-8}\,\mathrm{Hz}.
\]

This frequency lies within the sensitivity range of pulsar timing arrays (PTAs) and the Square Kilometre Array (SKA).
We compare the predicted signal with sensitivity curves from the NANOGrav 11-yr dataset \cite{NANOGrav2019}, the GPTA 40-yr data \cite{Baier2025}, and the SKA (e.g., \cite{Moore2015}).
The PTA sensitivity curves are generated using the \texttt{hasasia} package\footnote{\url{https://hasasia.readthedocs.io}} \cite{Hazboun2019}.

Given the estimated observer-frame lifetime of the system ($T \simeq 1.46 \times 10^4$ yr for $q=0.5$; see the detailed analysis in \textit{Period decay}), the GW frequency is expected to eventually enter the LISA band.
We model the full GW evolution using the inspiral–merger–ringdown waveform PhenomA \cite{Ajith2007}, which is sufficient for illustrative purposes \cite{Robson2019}.
Fig.~\ref{fig:GW} presents the complete GW evolutionary track of the system compared with the sensitivities of current and future GW detectors.
The GW signal from this binary may also be detectable by future space-based detectors such as $\mu$ARES \cite{2021ExA....51.1333S}.
Notably, this GW signal is among the strongest expected from known binary candidates (see Fig.~\ref{fig:GW} for comparison).

\subsubsection*{\rm{\textbf{Period decay}}} \label{sec:Pdecay} 

The orbital period of a close SMBH binary system would decay due to GW radiation. The observer-frame period is given by (e.g.~\cite{Robson2019})
\begin{equation}
P_0=16\pi \left(\frac{G\mathcal{M}}{c^3}\right)^{5/8} \left(\frac{T}{5}\right)^{3/8}\ ,
\label{eq:period}
\end{equation}
where $T$ is the observer-frame binary lifetime, and the chirp mass $\mathcal{M}$ is given by
\begin{equation}
\mathcal{M}=M_{\mathrm{BH}}(1+z)\left[\frac{q}{(1+q)^2}\right]^{\frac{3}{5}}\ ,
\label{eq:chirp-mass}
\end{equation}
where $q$ is the mass ratio. Therefore, given an observer-frame period of 299 days, a rest-frame BH mass of $\log(M_{\mathrm{BH}}/M_{\odot}) = 8.19$, and assuming that the mass ratio $q=0.5$, the observer-frame lifetime is $1.46\times 10^4$ yr, and the theoretical period decay is $2.11 \times 10^{-5} \ \mathrm{yr\ yr^{-1}}$.

\begin{figure*}
    \centering
    \includegraphics[width=\linewidth]{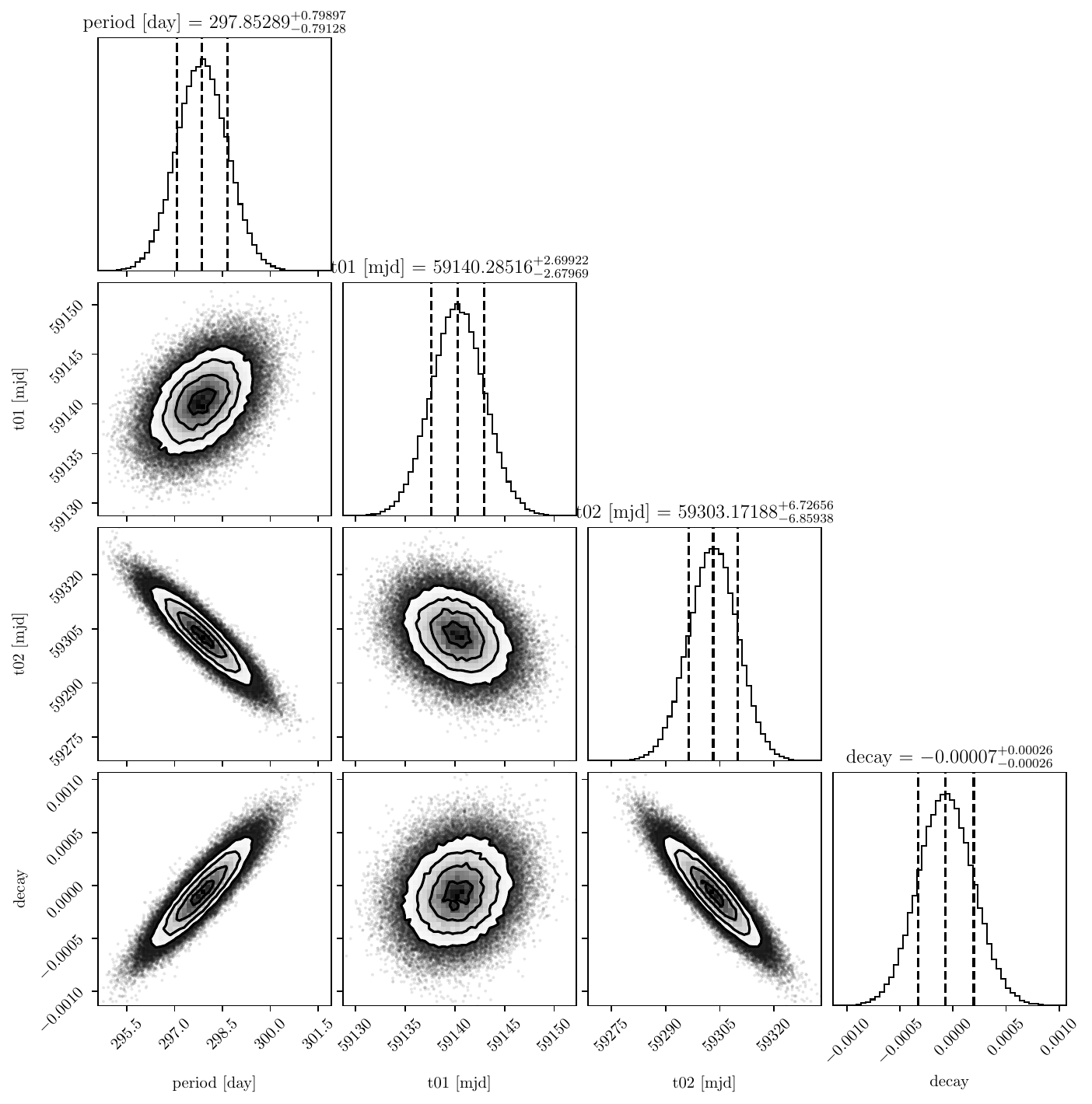}
    \caption{Posterior distributions for period decay parameters. Shown are $P_0$ (observer-frame period at $t_m$), $d$ (period decay rate, in units of $\mathrm{yr\,yr^{-1}}$), and $t_{01}$ and $t_{02}$ (phase zero points).}
    \label{fig:decay}
\end{figure*}

In principle, such a period decay is measurable.
However, given the current sparse temporal sampling and the limited observational baseline, detecting this small secular trend remains challenging.
Nevertheless, we attempt to constrain the decay signal using the combined Catalina and ZTF light curves.
The \textit{Gaia} photometry is excluded due to its shorter temporal baseline and limited number of data points. Given the expected small magnitude of the period decay, we model the period evolution as linear:
\begin{equation}
\mathcal{L} \varpropto \prod_{i=1}^N \frac{1}{\sqrt{2\pi}\sigma_i} \exp\left[-\frac{(X_i-M_i)^2}{2\sigma_i^2}\right]\ ,
\label{eq:lfdecay}
\end{equation}
where
\begin{equation}
M_i = 
\begin{cases}
    m+ A\sin\left[\frac{2\pi}{P_0+d(t-t_m)} (t-t_{01})\right]\ , & \text{if } t<t_\mathrm{b} \\
    m+ A\sin\left[\frac{2\pi}{P_0+d(t-t_m)} (t-t_{02})\right]\ , & \text{if } t\geq t_\mathrm{b}
\end{cases}
\label{eq:ldecay}
\end{equation}
is the $i$th data point predicted by the decay model, and $X_i$ represents the $i$th observed data points. Here, $m$ is the offset, $P$ is the period at the reference time $t_m=\mathrm{MJD}\,57565$, $t_{\rm b}$ is the epoch at phase flip, $d$ is the decay rate, and $t_{01}$, $t_{02}$ are the phase zero points for pre-shift and post-shift segments, respectively. We set a uniform prior for $q$, $A$, $P_0$, $d$, $t_{01}$, and $t_{02}$. We use the MCMC sampler \texttt{emcee}~\cite{Foreman-Mackey2013} to construct the posterior samples of the parameters. The statistical distributions of the parameters are shown in Fig.~\ref{fig:decay} (online). The median value of the decay is $-6.9 \times 10^{-5} \ \mathrm{yr\ yr^{-1}}$. While this aligns well with the theoretical prediction ($-2.11 \times 10^{-5} \ \mathrm{yr\ yr^{-1}}$), the substantial uncertainty (see Fig.~\ref{fig:decay} online) requires future observations to confirm significance.

\subsubsection*{\rm{\textbf{Host Galaxy Morphology and Structural Decomposition}}} \label{sec:Host} 

As J0933+2114 appears relatively smooth, we performed a two-dimensional structural decomposition using GALFIT V3.0 \cite{Peng2010} on Pan-STARRS1 $g$, $r$, and $i$-band images \cite{Pan-STARRS1}, which provide good spatial resolution (PSF FWHM $\sim 1.1\arcsec-1.3\arcsec$; pixel scale $0.258\arcsec$/pixel).

\begin{figure*}
    \centering
    \includegraphics[width=\linewidth]{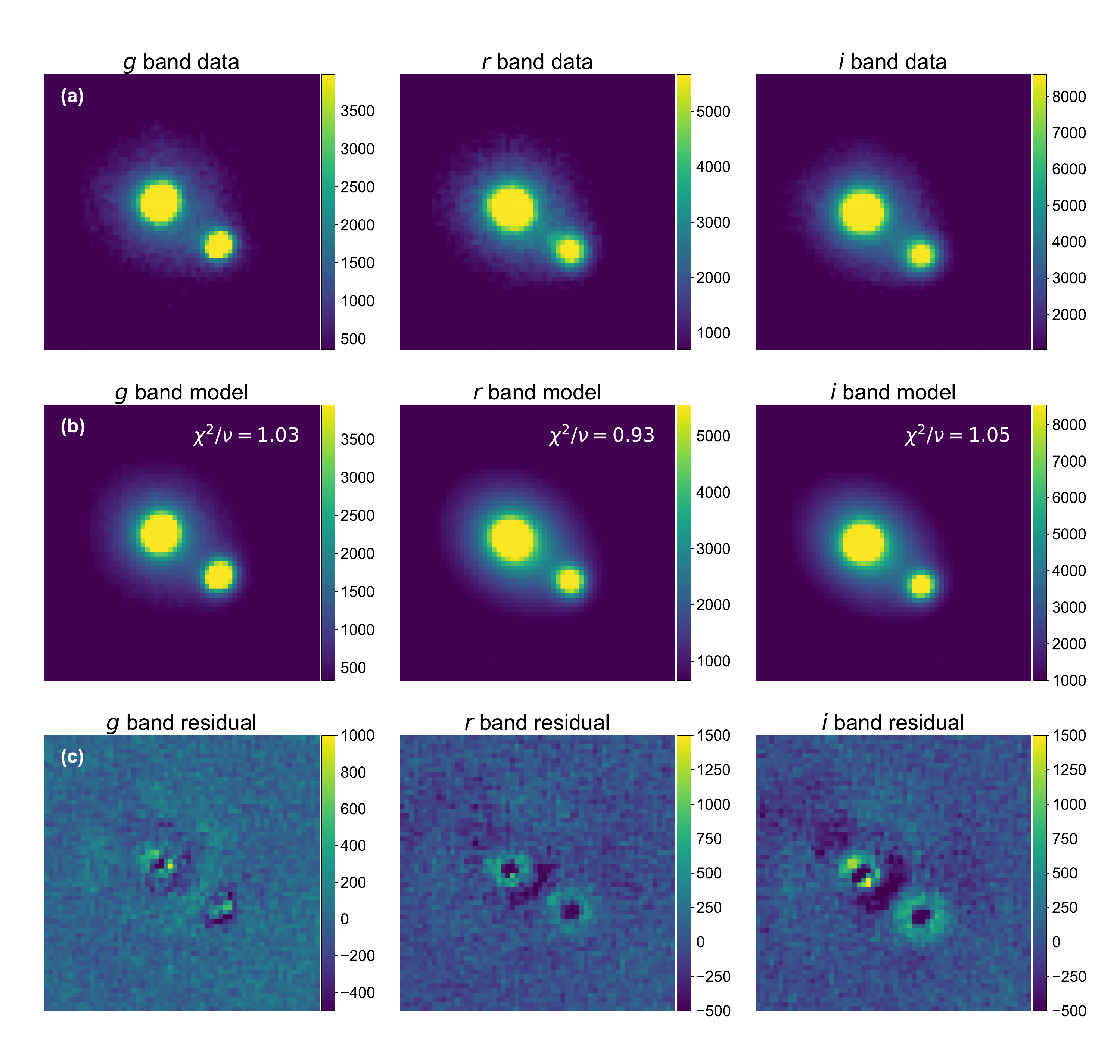}
    \caption{GALFIT structural decomposition of J0933+2114. The best-fit model was obtained from multi-band ($g$, $r$, $i$) Pan-STARRS1 imaging, using a configuration with an AGN nucleus plus disk for J0933+2114NE and a single AGN nucleus component for J0933+2114SW. The structural components include a PSF representing the unresolved AGNs and a Sérsic profile for the NE disk. 
Panel (a) shows the original image, Panel (b) the best-fit model, and Panel (c) the residual.}
    \label{fig:Decomposition}
\end{figure*}

The best-fit model, comprising two central PSF components for the AGNs (J0933+2114NE and J0933+2114SW) and a single Sérsic disk for J0933+2114NE, reproduces the observed images very well (Fig.~\ref{fig:Decomposition} online). 
The Sérsic indices of the J0933+2114NE disk are $n = 0.73$, $0.88$, and $0.85$ in the $g$, $r$, and $i$ bands, respectively, indicating a typical disk-dominated system ($n \sim 1$; \cite{1963BAAA....6...41S, 2005PASA...22..118G}). 
The derived nuclear magnitudes are $g=18.03$, $r=17.92$, and $i=17.39$ for J0933+2114NE, and $g=18.70$, $r=18.71$, and $i=18.26$ for J0933+2114SW.

We also tested more complex models. In one, J0933+2114NE included a bulge (AGN+disk+bulge) while J0933+2114SW remained a PSF (AGN only); in another, both J0933+2114NE and J0933+2114SW were modeled as an AGN+disk. Both configurations led to overfitting, likely due to the limited Pan-STARRS resolution (PSF FWHM $\sim 1.1-1.3\arcsec$), which cannot reliably resolve potential bulges or small disks near the nuclei. 
These tests indicate that J0933+2114SW does not host a typical massive disk, while the presence of a bulge in J0933+2114NE remains uncertain due to the spatial resolution limit. 
Combined with velocity dispersion measurements described above and the lack of visible host features around SW, this suggests that J0933+2114SW is likely a wandering accreting black hole not surrounded by a stellar bulge.

\subsubsection*{\rm{\textbf{The possible origin of J0933+2114SW}}}

Motivated by the imaging and kinematic evidence that J0933+2114SW lacks an identifiable stellar host and bulge, we consider the possibility that it represents a wandering, accreting SMBH. 
Such an object could plausibly originate from a past three-body interaction involving a binary SMBH at the center of J0933+2114NE, in which J0933+2114SW was dynamically ejected at high velocity. 
In this scenario, the ejection of J0933+2114SW would carry away orbital energy from the original binary, naturally driving it toward a more compact configuration. 
This process may therefore offer a possible explanation for why we observe an unusually close SMBH binary in J0933+2114NE at the present epoch.

To assess whether J0933+2114SW could have originated from the central region of the host galaxy, we reconstruct the galactic gravitational potential by modeling the rotation curve derived from the narrow H$\alpha$ velocity field of the entire system. 
Within this potential, we examine whether J0933+2114SW can be dynamically traced back to the galaxy center, and if so, constrain the required ejection velocity and the corresponding travel timescale. 
Below, we describe the kinematic modeling in detail and present the resulting constraints.

\paragraph*{\rm{\textbf{Modeling the Galaxy Kinematics Traced by Gas Emission}}} \label{sec:Galaxykine} 

We derive the galaxy kinematic properties by modeling the line-of-sight (LOS) velocity field traced by the narrow H$\alpha$ emission observed with KCWI (see Fig.~\ref{fig:spec_rep}c). 
The kinematic model is described by seven free parameters: the kinematic center ($X_0, Y_0$), disk inclination $i$, position angle of the major axis $\theta_{\rm PA}$, systemic LOS velocity $V_{\rm LOS}^{\rm sys}$, and the parameters $V_{\rm max}$ and $R_{\rm turn}$ defining the circular velocity profile $V_{\rm c}(R)$.

Assuming a geometrically thin disk with negligible thickness, the deprojected galactocentric radius $R_k$ and azimuthal angle $\theta_k$ for a spatial pixel located at $(X_{p,k}, Y_{p,k})$, expressed in a coordinate system aligned with the disk major and minor axes, are given by:
\begin{equation}
\label{eq:Rtheta}
\begin{aligned}
R_k &= \sqrt{(X_{p,k}-X_0)^2 + \left(\frac{Y_{p,k}-Y_0}{\cos i}\right)^2}, \\
\theta_k &= \arctan\!\left(\frac{(Y_{p,k}-Y_0)/\cos i}{X_{p,k}-X_0}\right).
\end{aligned}
\end{equation}

Under the assumption of purely circular motion in the disk plane, the LOS velocity at this position is modeled as
\begin{equation}
V_{\rm LOS}(X_{p,k}, Y_{p,k}) = V_{\rm LOS}^{\rm sys} + V_{\rm c}(R_k)\,\sin i\,\cos \theta_k ,
\label{eq:LOS velocity}
\end{equation}
where $V_{\rm c}(R_k)$ is the intrinsic circular velocity.

The circular velocity profile is parameterized using an empirical arctangent function,
\begin{equation}
V_{\rm c}(R) = V_{\rm max}\,\frac{2}{\pi}\arctan\!\left(\frac{R}{R_{\rm turn}}\right),
\label{eq:RC}
\end{equation}
which captures the rapid inner rise and asymptotic flattening characteristic of the disk galaxy rotation curve.  Here $R$ is the galactocentric radius.

The full set of free parameters is therefore
$\{X_0, Y_0, i, \theta_{\rm PA}, V_{\rm LOS}^{\rm sys}, V_{\rm max}, R_{\rm turn}\}$.
We determine the best-fit values by fitting Eqs.~(\ref{eq:Rtheta})–(\ref{eq:RC}) to the observed H$\alpha$ LOS velocity field and sampling the posterior distributions using an MCMC approach implemented with \texttt{emcee}. 
The resulting kinematic parameters are summarized in Table~\ref{tab:kinematic property} (online).

\begin{table}[htbp]
\centering
\caption{Best-fit kinematic properties for the galaxy.}
\label{tab:kinematic property}
\begin{tabular}{@{}ccccccc@{}}
\toprule
$X_0$ & $Y_0$ & $i$ & $\theta_{\rm PA}$ & $V_{\rm LOS}^{\rm sys}$ & $V_{\rm max}$ &  $R_{\rm turn}$ \\
(pixel) & (pixel) & (degree) & (degree) & ($\mathrm{km\,s^{-1}}$) & ($\mathrm{km\,s^{-1}}$) & (pixels)  \\
(1) & (2) & (3) & (4) & (5) & (6) & (7) \\
\midrule
48.62$^{+0.01}_{-0.02}$ & 57.95$^{+0.02}_{-0.02}$  & 44.22$^{+0.20}_{-0.19}$  & $-$18.17$^{+0.04}_{-0.04}$  & $-$1.43$^{+0.30}_{-0.29}$ &  456.70$^{+1.58}_{-1.51}$ & 3.52$^{+0.03}_{-0.03}$ \\
\bottomrule
\end{tabular}
\\\textit{Notes:} Columns: 
(1) Kinematic center along the image $X$ axis; 
(2) kinematic center along the image $Y$ axis; 
(3) inclination angle; 
(4) position angle, defined as the angle between the projected major axis $X_p$ and the image $X$ axis, increasing counterclockwise; 
(5) systemic LOS velocity; 
(6) maximum circular speed; 
(7) turnover radius of the rotation curve.
\end{table}

\paragraph*{\rm{\textbf{Galaxy potential from rotation curve}}} 
We next construct a parameterized mass model to fit the rotation curve derived above. 
The model comprises a stellar disk and a dark matter halo, such that the total circular velocity is given by
\begin{equation}
    V_{\mathrm{c}}^{2}(R) = V_{\mathrm{c,\ disk}}^{2}(R) + V_{\mathrm{c,\ halo}}^{2}(R),
\end{equation}
where $V_{\mathrm{c,\ disk}}$ and $V_{\mathrm{c,\ halo}}$ denote the contributions from the disk and halo components, respectively. 
We do not include a bulge component in the mass model, as its contribution is not well constrained by either the available imaging data or the observed rotation curve.
Each component is derived from its gravitational potential via
\begin{equation}
    V_{\mathrm{c,\ disk/halo}}^{2}(R) = R\,\frac{\partial \Phi_{\mathrm{disk/halo}}}{\partial R}.
\end{equation}

For the disk component, we adopt a Miyamoto--Nagai potential \cite{MN75},
\begin{equation}
    \Phi_{\mathrm{disk}}(R, z) = -\frac{G M_{d}}{\sqrt{R^2 + \left(a + \sqrt{z^2 + b^2}\right)^2}},
\end{equation}
where $M_{d}$ is the disk mass and $a$ is the radial scale length, both treated as free parameters in the fit. 
The vertical scale parameter is fixed to $b = 0.2a$, a value typical for disk galaxies \cite{BT87}.

The dark matter halo is modeled using a Navarro--Frenk--White (NFW) profile \cite{NF95, NF96, NF97}, with gravitational potential
\begin{equation}
\label{eq:halo}
    \Phi_{\mathrm{halo}}(r) = -\frac{4\pi G \rho_{0} r_{s}^{3}}{r}
    \ln\!\left(1 + \frac{r}{r_{s}}\right),
    \quad r = \sqrt{R^{2} + z^{2}},
\end{equation}
where $\rho_{0}$ and $r_{s}$ are the characteristic density and scale radius of the halo, respectively, and are treated as free parameters.

\begin{figure*}
    \centering
    \includegraphics[scale=0.8]{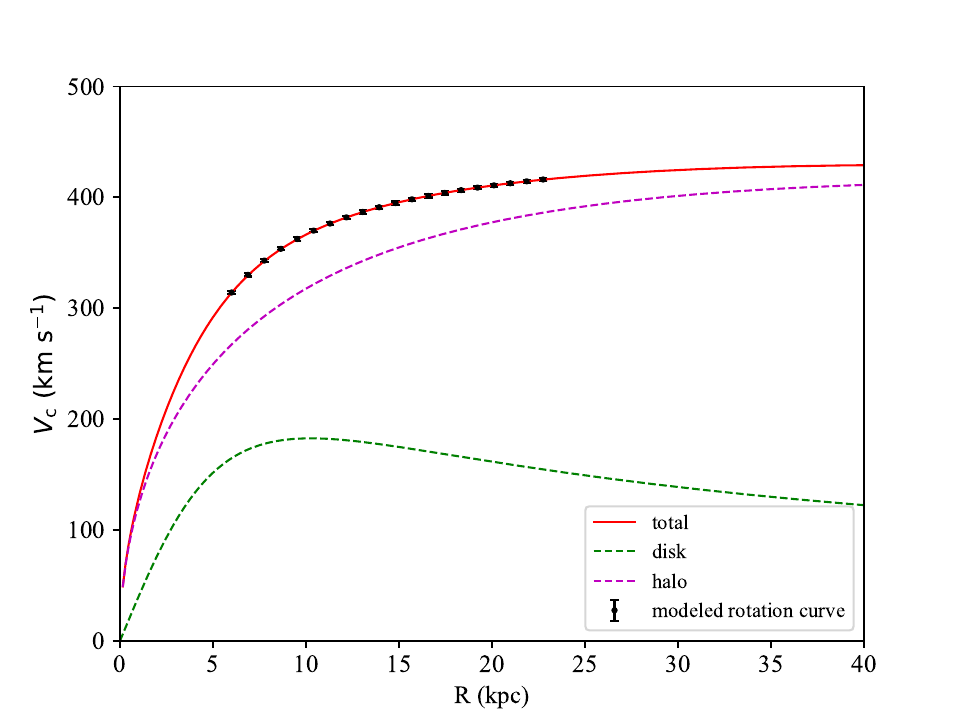}
    \caption{Best-fit rotation curve of J0933+2114. 
    The black points show the rotation curve derived from the kinematic modeling.
    The red solid line represents the total circular velocity predicted by the best-fit mass model, obtained by combining the disk and dark matter halo components.
    The individual contributions from the disk and halo are shown as colored dashed lines.}
    \label{fig:RCfitting}
\end{figure*}

Using the best-fit parameters for both the disk and halo components, we reconstruct the gravitational potential of the galaxy. 
This potential forms the basis for the subsequent orbital integration analysis.
The resulting best-fit rotation curve, together with the individual contributions from the disk and halo, is shown in Fig.~\ref{fig:RCfitting} (online).

\begin{table}
\centering
\caption{Top ten backward orbital integrations achieving the smallest pericentric distances to the galaxy center, along with the corresponding present-day velocity and position parameters of J0933+2114SW.}
\begin{tabular}{ccccccccc}
\toprule
Rank & $r_{\rm closest}$ & $t_{\rm back}$ & $V_{\rm ejection}$ & $V_{\phi}$ & $V_R$& $V_Z$ & $R$ & $Z$ \\ 
 & (kpc) & (Myr) & ($\rm km\,s^{-1}$) & ($\rm km\,s^{-1}$) & ($\rm km\,s^{-1}$) & ($\rm km\,s^{-1}$) & (kpc) & (kpc)\\ 
\midrule
1 & 0.01 & $-180.8$ & 1189.49 & $0.62$&$-902.39$&$179.87$ & $10.35$&$-1.21$\\
2 & 0.04 & $-193.9$ & 983.04  & $-1.45$&$-570.77$&$276.72$ & $10.01$&$-2.40$\\
3 & 0.05 & $-195.6$ & 1209.98 & $0.23$&$-872.85$&$364.68$ & $9.84$&$-3.27$\\
4 & 0.05 & $-129.3$ & 1093.55 & $-1.61$&$-623.76$&$436.12$ & $9.76$&$-5.84$\\
5 & 0.05 & $-188.9$ & 1201.04 & $-1.21$&$-795.93$&$463.41$ & $9.72$&$-4.89$\\
6 & 0.06 & $-138.5$ & 1110.95 & $-3.59$&$-795.53$&$195.36$ & $10.24$&$-1.56$\\
7 & 0.06 & $-143.4$ & 1121.53 & $4.63$&$-817.83$&$145.06$ & $10.48$&$-0.84$\\
8 & 0.06 & $-176.5$ & 1183.06 & $-0.25$&$-716.96$&$511.71$ & $9.79$&$-6.14$\\
9 & 0.06 & $-119.7$ & 1067.06 & $1.98$&$-728.80$&$213.44$ & $10.12$&$-1.96$\\
10 & 0.06 & $-156.9$ & 1152.08 & $4.54$&$-626.55$&$519.00$ & $10.06$&$-7.55$\\
\bottomrule
\end{tabular}
\label{table:orbits}
\end{table}

\begin{figure*}
    \centering
    \includegraphics[width=1\linewidth]{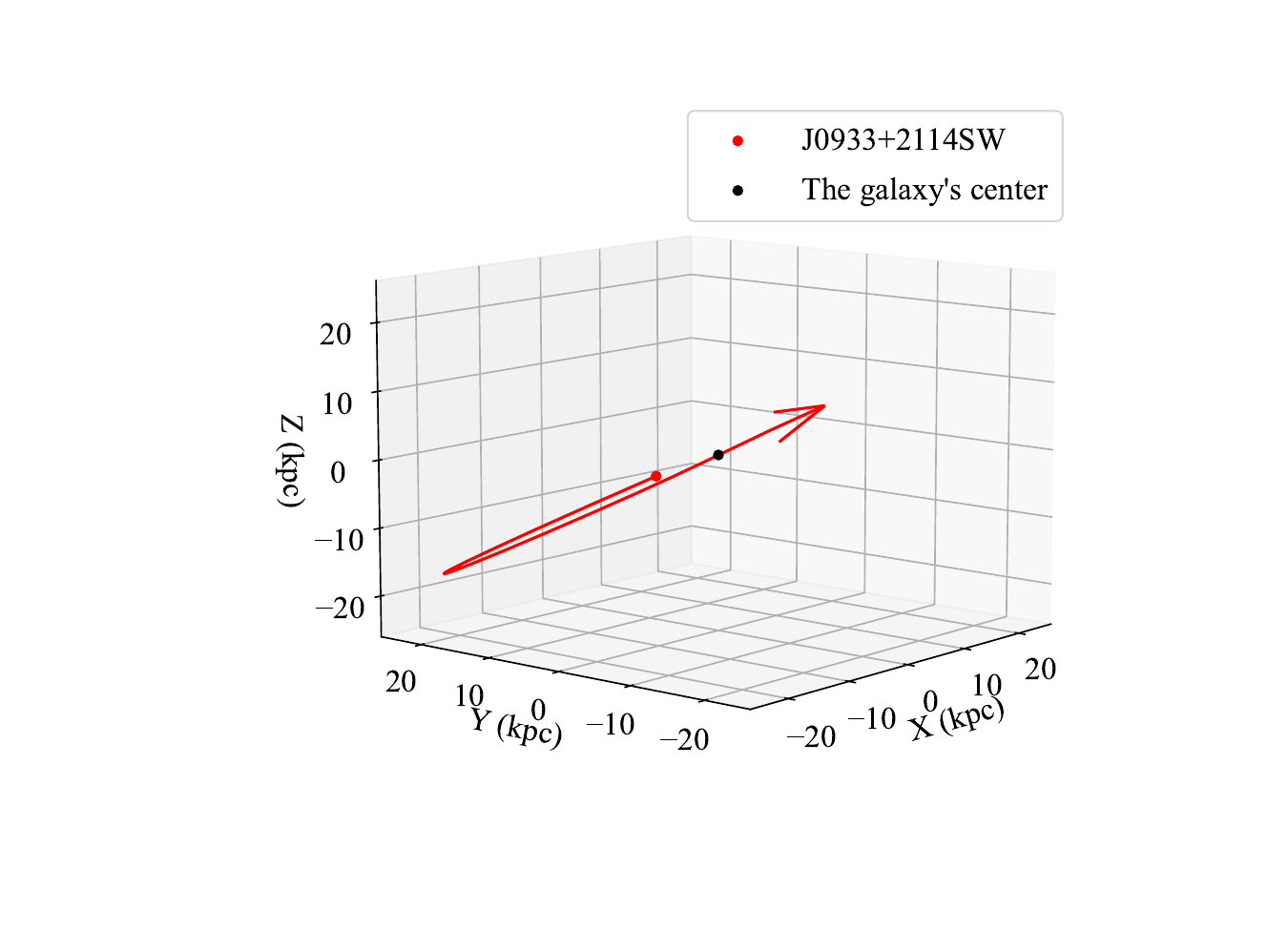}
    \caption{Closest backward orbit of J0933+2114SW to the galaxy center. The red line with arrow marks the backward orbit of J0933+2114SW that reached its closest approach to the galaxy center (black point) at 0.01~kiloparsec (kpc). The red dot presents the present-day positions of J0933+2114SW.}
    \label{fig:orbit}
\end{figure*}

\begin{figure*}
    \centering
    \includegraphics[width=\linewidth]{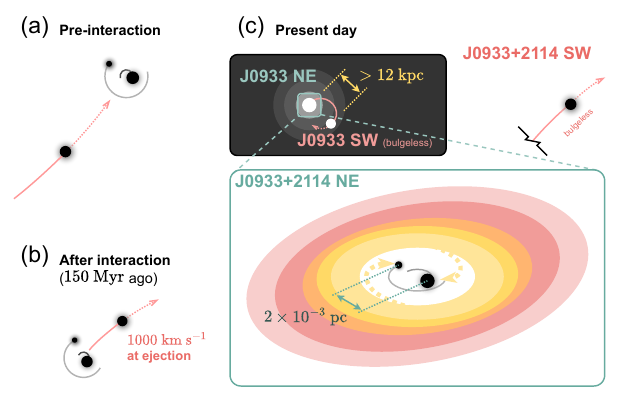}
    \caption{A cartoon schematic illustrating the three-body interaction and the ejection of one black hole. (a) Schematic illustration of the third SMBH approaching the pre-existing binary. 
(b) Backward orbital integrations (see the \textit{The possible origin of J0933+2114SW} Section in the Supplementary Materials) suggest that the third SMBH was ejected at $10^3\ \mathrm{km\,s^{-1}}$ in a close three-body encounter $\sim150\ \mathrm{Myr}$ ago (see the \textit{The possible origin of J0933+2114SW} Section in the Supplementary Materials).
(c) The present-day configuration of the J0933+2114 system: a mpc binary at 
J0933+2114NE and a high-velocity wandering SMBH not surrounded by a stellar bulge at J0933+2114SW.}
    \label{fig:cartoon}
\end{figure*}

\paragraph*{\rm{\textbf{Backward orbit integrations}}}
\label{sec:backward} 

To investigate the orbital history of J0933+2114SW, we first explore its allowed phase-space distribution in the galaxy center-of-mass (COM) frame. 
Observationally, J0933+2114SW exhibits a significant kinematic offset.
Its LOS velocity inferred from the broad emission line H${\alpha}$ is
$V_{\rm LOS}=372.94\pm43.86~\mathrm{km~s^{-1}}$ relative to the kinematic center.
At its deprojected galactocentric radius, the rotation curve predicts a local LOS velocity that is lower by $140.63\pm43.86~\mathrm{km~s^{-1}}$, indicating J0933+2114SW is traveling the galaxy at a quite high speed.
This motivates a detailed exploration of its three-dimensional velocity and orbital history.

In the simplest case where J0933+2114SW lies within the disk plane (i.e., $Z=0$), the observed LOS velocity can be decomposed as
\begin{equation}
\label{eq:vlos_decomp}
    V_{\rm LOS}
    = V_{\rm LOS}^{\rm sys}
      + V_{\phi}\cos\theta\,\sin i
      + V_{R}\sin\theta\,\sin i
      + V_{Z}\cos i ,
\end{equation}
where $V_{\rm LOS}^{\rm sys}$ is the systemic LOS velocity of the galaxy and $i$ is the disk inclination, both determined from the kinematic modeling (see Table~\ref{tab:kinematic property} online). 
The in-plane azimuthal angle of J0933+2114SW is $\theta=-26.03^{\circ}$, derived using Eq.~(\ref{eq:Rtheta}). 
The velocity components are defined in the disk frame: $V_{\phi}$ is the tangential component in the direction of rotation, $V_{R}$ is the in-plane radial component (positive outward), and $V_{Z}$ is the vertical component along the disk normal, taken to be positive toward the far side such that it contributes $V_{Z}\cos i$ to a receding LOS velocity.

In the more general case where J0933+2114SW is displaced from the disk plane by a vertical distance $Z$ (with $Z>0$ indicating the far side of the disk), the deprojection of its in-plane coordinates depends explicitly on $Z$. 
Equation~(\ref{eq:Rtheta}) then generalizes to
\begin{equation}
\label{eq:Rtheta_Z}
\begin{aligned}
R &= \sqrt{(X_p-X_0)^2 + \left(\frac{Y_p-Y_0 - Z\sin i}{\cos i}\right)^2}, \\
\theta &= \arctan\!\left(\frac{(Y_p-Y_0 - Z\sin i)/\cos i}{X_p-X_0}\right).
\end{aligned}
\end{equation}
The LOS velocity decomposition still follows Eq.~(\ref{eq:vlos_decomp}), with $\theta$ updated accordingly.
For reference, in the $Z=0$ case, the deprojected galactocentric radius of J0933+2114SW is $R=10.81~\mathrm{kpc}$ (11.88 pixels from J0933+2114SW to the kinematic center).

Within this framework, we treat $Z$ as a free parameter drawn from a broad uniform prior,
$Z\sim\mathcal{U}(-10.81,\,10.81)\ \mathrm{kpc}$.
For each sampled $Z$, we compute the corresponding $(R,\theta)$ and infer the posterior distribution of the three disk-frame velocity components
$\boldsymbol{x}\equiv(V_{\phi},V_{R},V_{Z})$
from the measured $V_{\rm LOS}$ (including its uncertainty) using an MCMC approach.
We adopt independent uniform priors on each velocity component,
\[
V_{n}\sim\mathcal{U}(-1000,\,1000)\ \mathrm{km\,s^{-1}},\qquad n\in\{\phi,R,Z\}.
\]
From $1.0\times10^{6}$ posterior samples, we obtain median values and 68\% credible intervals of
$V_{\phi}=223.9^{+481.8}_{-531.6}\ \mathrm{km\,s^{-1}}$,
$V_{R}=-112.2^{+634.0}_{-551.4}\ \mathrm{km\,s^{-1}}$,
and
$V_{Z}=321.0^{+411.3}_{-466.4}\ \mathrm{km\,s^{-1}}$.

We then integrate the backward orbit of J0933+2114SW using the Python package \texttt{galpy} \cite{Bovy2015}. 
The integrations are performed using three-dimensional positions and velocities drawn from the posterior samples, within the galaxy gravitational potential derived from the rotation curve and mass modeling (Eqs.~\ref{eq:RC}–\ref{eq:halo}). 
Each orbit is integrated backward for 200~Myr using 2000 time steps.

The ten orbital realizations that reach the smallest pericentric distances (i.e., the closest approaches to the galaxy center) are listed in Table~\ref{table:orbits} (online). 
Adopting a pericentric-distance threshold of $r_{\rm peri}<0.5$~kpc as a criterion for a possible return to the galactic center leaves 646 viable orbital solutions. 
These trajectories indicate that J0933+2114SW can be traced back to the galaxy center $150 \pm 30$~Myr ago, with inferred ejection velocities on the order of $\sim10^{3}\ \mathrm{km\,s^{-1}}$. 
An example of the closest backward-integrated orbit is shown in Fig.~\ref{fig:orbit} (online).

\paragraph*{\rm{\textbf{Three-body interactions}}} \label{sec:three}

The backward orbital analysis suggests that J0933+2114SW could be traced back to the center of its host galaxy approximately 150~Myr ago, with an ejection velocity of $\sim1000~\mathrm{km~s^{-1}}$. 
From this perspective, a wandering, offset AGN not surrounded by a stellar bulge like J0933+2114SW could plausibly have undergone a strong three-body interaction with the binary SMBH in J0933+2114NE. 

Considering only GW radiation \cite{1964PhRv..136.1224P}, a circular binary with total mass 
$\log(M_{\mathrm{BH}}/M_{\odot}) = 8.19$ and mass ratio $q = 0.5$ is estimated to have had a separation of $\sim21.5$~mpc roughly 150~Myr ago, given the current separation of 2.05~mpc. This corresponds roughly to a binary orbital velocity of $\sim5600~\mathrm{km~s^{-1}}$ at that time. 
Including stellar scattering or triaxiality of the dark matter halo 
(\cite{1996NewA....1...35Q, 2002MNRAS.331..935Y, 2020ApJ...897...86C}; see also Ref.~\cite{2025CQGra..42k3001L} for a recent review) 
does not significantly change the orbital separation within 150~Myr. 
For gas-rich environments, although outcomes depend on many parameters, the orbital separation could be larger by a factor of $\sim2$--4 compared to the purely GW-driven case, i.e., up to $\sim43$~mpc (corresponding roughly to an orbital velocity of $\sim3900~\mathrm{km~s^{-1}}$) 
or $\sim86$~mpc (orbital velocity $\sim2800~\mathrm{km~s^{-1}}$).

Under these conditions, a strong three-body interaction among three SMBHs of comparable mass 
could plausibly eject a $\sim10^8\,M_\odot$ black hole at a velocity of $\sim1000~\mathrm{km~s^{-1}}$ 
\cite{2005LRR.....8....8M}. Such interactions could in principle contribute to orbital hardening of the binary, 
although the exact impact on the binary orbit is highly uncertain and cannot be robustly quantified here.

Finally, we assess whether the accretion disk in J0933+2114SW can survive for $\sim150$~Myr. We estimate the Eddington ratio of J0933+2114SW using the $L_{5100}$ luminosity and the black hole mass derived from the Keck/KCWI spectra (see the analyses in \textit{Spectral Analysis} and \textit{Black Hole Mass Estimation}). We obtain an Eddington ratio of $\lambda_{\rm Edd} \simeq 0.02$, indicating a low accretion state. At such a low accretion rate, the black hole mass would not grow significantly over the past 150~Myr. Adopting the viscous (diffusion) timescale of the accretion disk as a proxy for its evolutionary timescale \cite{2005ApJ...634..901Y}, we find that a disk like that in J0933+2114SW can persist for several hundred Myr, suggesting that the accretion disk could survive even 150~Myr after a three-body ejection event.

In summary, the above analysis suggests that J0933+2114SW may be a wandering SMBH that was ejected during a three-body interaction. We note, however, that other mechanisms cannot be ruled out, such as tidal stripping during galaxy mergers.